\documentclass[11pt]{article}
\usepackage{amsmath,amssymb,amsthm}
\usepackage[margin=1in]{geometry}
\usepackage{graphicx}

\newtheorem{theorem}{Theorem}
\newtheorem{proposition}{Proposition}
\newtheorem{lemma}{Lemma}
\newtheorem{corollary}{Corollary}
\theoremstyle{remark}
\newtheorem{remark}{Remark}
\newtheorem{example}{Example}

\newcommand{\reals}{\mathbb{R}}
\newcommand{\E}{\mathbb{E}}
\newcommand{\Prob}{\mathbb{P}}
\newcommand{\Sk}{\mathsf{S}_k}
\newcommand{\dd}{\mathrm{d}}

\title{Lower Bounds for List Estimation}
\author{Neri Merhav\\
The Viterbi Faculty of Electrical and Computer Engineering\\
Technion -- Israel Institute of Technology\\
Technion City, Haifa 3200003, Israel\\
{\tt merhav@technion.ac.il}}
\date{}

\begin{document}
\maketitle

\begin{abstract}
In $k$-list estimation, an estimator produces $k$ candidate estimates of an
unknown parameter vector $\theta$ of a general dimension $d$ from a single
observation, and its performance is measured by the mean squared distance
between $\theta$ and the nearest candidate. Lower bounds for this problem have
so far been available only for a decentralized benchmark. We derive lower
bounds in the spirit of the classical lower bounds of parameter estimation
theory. Our main results are list versions of the Chazan--Zakai--Ziv (CZZ)
bound, based on a reduction to a hypothesis testing problem with many
hypotheses and a decision rule that outputs $k$ of them, induced by the list
through a partition into cells. For a vector parameter, the
hypotheses are placed on a lattice, which is needed for the correct decay rate
$k^{-2/d}$. In numerical examples with ambiguity, including frequency
estimation, the scalar list CZZ bound is the tightest of our Bayesian bounds,
and it captures the threshold effect, which a list moves to a lower signal-to-noise
ratio. As a baseline, the Shannon lower bound at rate $\ln k$, applied to the
posterior, gives an entropy-power bound, and, via Stam's inequality, a list
version of the Van Trees bound, which does not capture the threshold effect.
We also extend minimax lower bounds based on a few test points to list
estimators, for general loss functions. For a scalar parameter, we prove a
local asymptotic minimax theorem for lists: under differentiability in
quadratic mean, the normalized local minimax $k$-list mean squared error over
shrinking neighborhoods of a parameter value $\theta^\circ$ is at least $D_k/J_1(\theta^\circ)$, where $D_k$ is the minimum mean squared error of
a $k$-point quantizer of a standard Gaussian variable and $J_1(\theta^\circ)$
is the Fisher information of one observation. In the Gaussian location model,
this bound is attained, and all our bounds decay at the correct rate.\\

\end{abstract}

\section{Introduction}
\label{sec:intro}

In classical parameter estimation, one observation is mapped into one
estimate. In the recently proposed framework of \emph{list estimation}
\cite{ZGSR26}, a single observation is mapped into a list of $k$ candidate
estimates, and the performance is measured by the mean squared distance
between the true parameter and the closest candidate.

The motivation is that in many systems, the estimate is not the final
decision, but an intermediate result that is passed to a later stage, which
can test, refine, or choose among several candidates obtained from the same
measurement. Several examples are given in \cite{ZGSR26}: in beam sweeping in
millimeter-wave communication, the performance is determined by the beam
whose direction is closest to that of the channel; in multi-robot target
search, the detection time is dominated by the robot that starts closest to
the target; in parallel experimental design and hyperparameter search, it
suffices that one of the configurations tried is close to optimal; and in
medical imaging under limited resources, a few plausible reconstructions may
be produced from the same low-cost measurements before deciding whether a
more accurate follow-up examination is needed. In all these examples,
performance is governed by the best candidate in the list, and the minimum of
the $k$ squared errors is a natural and analytically tractable performance
measure.

The concept has a natural counterpart in channel coding, namely,
\emph{list decoding} \cite{Elias57,Wozencraft58}, where the decoder outputs a
short list of candidate messages, an error is declared only if the
transmitted message is not on the list, and the list is later reduced to a
single message by cheaper means, such as an outer code or a cyclic redundancy
check. List decoding has proved fruitful both as an analysis tool
\cite{Forney68} and as a practical technique \cite{TV15}; the analogy is also
pointed out in \cite{ZGSR26}. In the same way that the list decoding error
probability quantifies how much of the decoding difficulty is due to a few
competing messages, the $k$-list mean squared error quantifies how much of
the estimation error is due to ambiguity among a few competing values of the
parameter. This is particularly relevant in problems with a threshold effect,
such as estimation of frequency \cite{RB74}, time delay, or direction of
arrival at low signal-to-noise ratio, where the posterior density typically has several
pronounced peaks, and the mean squared error of a single estimate is
dominated by occasional large errors, which occur when the estimate locks
onto a wrong peak. A short list that contains the locations of the few
highest peaks may already contain a candidate close to the true parameter,
and the remaining ambiguity can often be resolved later, for example, by an
additional measurement focused on the candidates only. Thus, a list estimator
is useful whenever acquiring more observations is expensive, whereas testing
a few candidates is relatively cheap.

In \cite{ZGSR26}, the problem is studied in the Bayesian setting. It is shown
there that optimal $k$-list estimation is equivalent to optimal $k$-point
quantization of the posterior density, and an exact high-resolution
asymptotic expansion of the optimal performance is derived for $k\to\infty$.
The lower bounds in \cite{ZGSR26} are confined to a decentralized benchmark,
where $k$ agents with conditionally independent observations each apply a
fixed local rule.

Classical (single-estimate) estimation theory offers a rich arsenal of lower
bounds on the mean squared error \cite{BV07}: the Cram\'er--Rao bound
\cite{Cramer46,Rao45}, the Barankin bound \cite{Barankin49}, the Van Trees
inequality \cite{VanTrees68}, the Bobrovsky--Zakai bound \cite{BZ76}, the
Weiss--Weinstein bound \cite{WW85}, the Ziv--Zakai bound \cite{ZZ69} and its
improvement by Chazan, Zakai and Ziv \cite{CZZ75} (the CZZ bound), and the
extensions of the latter \cite{BT74,BSEV97}. The purpose of this work is to
develop list counterparts of such bounds. The bounds that are based on the
Cauchy--Schwarz inequality do not extend directly, because the identity of
the candidate nearest to the parameter depends on the parameter itself
(Section~\ref{sec:discussion}). We therefore follow two other routes: an
information-theoretic one, based on the entropy of the posterior, and a
hypothesis testing one, in the spirit of the Ziv--Zakai family. Our main
results, for a parameter of a general dimension $d$ unless stated otherwise,
are as follows.
\begin{enumerate}
\item In the Gaussian location model with parameter space $\reals^d$, the
minimax $k$-list mean squared error is $\sigma^2D_{k,d}$, where $\sigma^2$ is
the noise variance per coordinate and $D_{k,d}$ is the minimum mean squared
error of a $k$-point quantizer of a standard Gaussian vector in $\reals^d$
(Proposition~\ref{prop:gauss}). This standard result is our benchmark.
\item An entropy-power bound and a list version of the Van Trees bound
(Theorem~\ref{thm:entropy} and Corollary~\ref{cor:vt}). The former is the
Shannon lower bound \cite{Shannon59,Berger71} at rate $\ln k$, applied to the
posterior; for $k=1$, it is the estimation counterpart of Fano's inequality
\cite[Theorem~8.6.6]{CT06}. Our contribution here is the list interpretation
(the index of the nearest candidate is side information with at most $k$
values) and the consequence, via Stam's inequality, that the Van Trees bound
extends to lists with the factor $k^{-2/d}$. These bounds are short
consequences of known results, and they serve as a baseline.
\item List versions of the CZZ bound (Theorems~\ref{thm:zz}
and~\ref{thm:zzvec}), which are the main results of this paper, based on a reduction to a test among $M$ hypotheses,
equally spaced for $d=1$ and on a lattice for general $d$, with a decision
rule that outputs $k$ of them. For $k=1$, the scalar bound is an $M$-ary
Ziv--Zakai bound of the type studied in \cite{Bell95,JDC24}, and the reduction
to $M$ equally spaced hypotheses was used in \cite{Merhav12} for large
deviations bounds in modulation-estimation. The new elements are the decision
rule with $k$ outputs, induced by the list through a partition into cells,
and, for $d\ge2$, the lattice construction, which yields the correct decay
rate $k^{-2/d}$; for the hexagonal and square lattices, the constants are
evaluated from an exact formula. In the numerical examples, the scalar list CZZ bound is the
tightest of our bounds in the regime of ambiguity, and, unlike the list Van
Trees bound, it captures the threshold effect.
\item List versions of minimax lower bounds based on a few test points
(Propositions~\ref{prop:pigeon} and~\ref{prop:convex}), extending some of the
bounds of \cite{Merhav24}; they hold for general loss functions and are stated
in terms of the minimum probability of list error in an auxiliary test.
\item A local asymptotic minimax theorem for lists (Theorem~\ref{thm:lan}):
for $d=1$ and a family that is differentiable in quadratic mean, the
normalized local minimax $k$-list mean squared error over shrinking
neighborhoods, $\mathcal{R}_k^\circ(\theta^\circ)$, is at least
$D_k/J_1(\theta^\circ)$, where $J_1(\theta^\circ)$ is the Fisher information
of one observation, with equality when there is an estimator that is
asymptotically normal with variance $1/J_1(\theta^\circ)$, locally uniformly,
and whose normalized squared error is uniformly integrable.
\item Since list estimation without observations is plain quantization, the
Bayesian bounds also bound the distortion of $k$-point vector quantizers; for
$d=1$, the scalar list CZZ bound is tight for the uniform density.
\end{enumerate}

Table~\ref{tab:summary} summarizes the bounds in the Gaussian location model.
For $d=1$, all of them have the correct decay rate $k^{-2}$. The entropy-power,
list Van Trees and scalar list CZZ bounds all give $\sigma^2/k^2$, short of the
exact value $\sigma^2D_k$ by the factor $k^2D_k$, which increases (numerically)
from $1$ at $k=1$ to $\sqrt{3}\pi/2\approx2.72$ (Section~\ref{sec:discussion}).
The test-point bounds give smaller constants, but hold for general losses
without regularity conditions. For $d\ge2$, the lattice list CZZ bound loses
the factor $\kappa^{2/d}$ relative to the entropy-power bound, where $\kappa$
is the packing density of the lattice ($\pi/\sqrt{12}\approx0.907$ for the
hexagonal lattice). Beyond the Gaussian model, the entropy-power bound is
nearly tight when the posterior consists of $k$ well separated, nearly
Gaussian modes of equal weights (Example~\ref{ex:mixture}), while in the
examples of Section~\ref{sec:numerical}, one with an ambiguous sign and one of
frequency estimation with a threshold effect, the scalar list CZZ bound is the
tightest of our bounds in the regime of ambiguity. The latter example also
shows how a list moves the threshold to a lower signal-to-noise ratio.

\begin{table}[t]
\centering
\begin{tabular}{|l|c|c|c|}
\hline
 & result & $d=1$ & general $d$\\
\hline
exact minimax value & Prop.~\ref{prop:gauss} & $D_k$ & $D_{k,d}$\\
entropy-power bound & Thm.~\ref{thm:entropy} & $1/k^2$ & $dk^{-2/d}$\\
list Van Trees bound & Cor.~\ref{cor:vt} & $1/k^2$ & $dk^{-2/d}$\\
scalar list CZZ bound & Thm.~\ref{thm:zz} & $1/k^2$ & --\\
lattice list CZZ bound & Thm.~\ref{thm:zzvec} & $1/k^2$ &
$d\kappa^{2/d}k^{-2/d}$\\
test-point bound (local) & Prop.~\ref{prop:pigeon} & $0.3314/k^2$ &
$\kappa^{2/d}k^{-2/d}\sup_{u}u^2\Prob\{\|Z\|>u\}$\\
local asymptotic minimax & Thm.~\ref{thm:lan} & $D_k$ & --\\
\hline
\end{tabular}
\caption{The minimax $k$-list mean squared error in the Gaussian location
model $Y=\theta+Z$, $Z\sim\mathcal{N}(0,I_d)$, $\theta\in\reals^d$, and the
values of the lower bounds of this paper for this model. Here, $\kappa=\kappa_{\mathcal{L}}$ is
the packing density of the lattice used ($\kappa=1$ for $d=1$), and the last
two rows are lower bounds on the local asymptotic minimax value
$\mathcal{R}_k^\circ(\theta^\circ)$ (Subsection~\ref{subsec:local}), which, in
this model, equals the minimax value in the first row; the lower bound of
Theorem~\ref{thm:lan} is attained.}
\label{tab:summary}
\end{table}

Returning several candidates, of which only the best counts, appears also in
\emph{list-decodable learning} in robust statistics
\cite{BBV08,CSV17,DKS18,CCKL25}, where the list is needed because of
adversarial contamination rather than genuine ambiguity, and in
\emph{multiple choice learning} \cite{GBK12,LPCRCB16}, whose loss amounts to
quantization of a conditional distribution \cite{RLDBTNH17,LPRFEXP24}; lower
bounds of the kind derived here do not seem to have been studied there. In
\emph{guessing subject to distortion} \cite{AM98a,AM98b,CM22}, candidates are
generated until one of them is within a prescribed distortion, whereas here,
the number of candidates is fixed. In the henchman problem of
information-theoretic secrecy \cite{SC16}, an eavesdropper produces a list of
reconstructions of the source sequence, and secrecy is measured by the minimum
distortion in the list.

The paper is organized as follows. Section~\ref{sec:setup} formulates the
problem, Section~\ref{sec:gauss} treats the Gaussian location model,
Sections~\ref{sec:entropy}--\ref{sec:testpoints} derive the entropy-power and
list Van Trees bounds, the list CZZ bounds, and the test-point bounds,
Section~\ref{sec:numerical} compares them numerically, and
Section~\ref{sec:discussion} concludes with a discussion and open problems.

\section{Problem Formulation}
\label{sec:setup}

All results are stated for a general dimension $d$, except for the scalar
list CZZ bound in Subsection~\ref{subsec:zzscalar}, whose proof is simplest
and whose constant is slightly better for $d=1$, and for Lemma~\ref{lem:nopsi},
Theorem~\ref{thm:lan}, the discussion of the gap in the constant and
Open Problem~2 in Section~\ref{sec:discussion}. The numerical
comparisons in Section~\ref{sec:numerical} are for $d=1$.

Let $\theta$ be a parameter taking values in a Borel set
$\Theta\subseteq\reals^d$ of positive Lebesgue measure,\footnote{A parameter
that lives on a lower-dimensional set, such as a direction on a sphere, has no
density on $\reals^d$. Such cases are covered here only through a
parametrization in local coordinates, in which case the error is measured in
these coordinates.} and let $Y$ be an observation taking values in a
measurable space $\mathcal{Y}$, whose distribution, given $\theta\in\Theta$,
has a density $f(y|\theta)$ with respect to a $\sigma$-finite measure $\mu$
on $\mathcal{Y}$. In the Bayesian setting, $\theta$ is a random vector with a
prior density $p$ on $\reals^d$ that vanishes outside $\Theta$, and then
$(\theta,Y)$ has the joint density $p(\theta)f(y|\theta)$, where we adopt the
convention that $p(\theta)f(y|\theta)=0$ for $\theta\notin\Theta$, even if
$f(y|\theta)$ is not defined there. The marginal density of $Y$ is
$f_Y(y)=\int_{\reals^d}p(\theta)f(y|\theta)\dd\theta$, and the posterior density
of $\theta$ given $Y=y$ is $\pi(\theta|y)=p(\theta)f(y|\theta)/f_Y(y)$.
Throughout, $\|\cdot\|$ denotes the Euclidean norm, $\omega_d$ denotes the
volume of the unit ball in $\reals^d$, and $I_d$ is the $d\times d$ identity
matrix. For $\sigma>0$, we denote by
\begin{equation}
\label{eq:phisigma}
\phi_\sigma(z)=\frac{1}{(2\pi\sigma^2)^{d/2}}\exp\left\{-\frac{\|z\|^2}
{2\sigma^2}\right\},\qquad z\in\reals^d,
\end{equation}
the density of $\mathcal{N}(0,\sigma^2I_d)$, and by
$Q(u)=\int_u^\infty \mathrm{e}^{-t^2/2}\dd t/\sqrt{2\pi}$ the tail function of the standard
scalar Gaussian distribution.

A $k$-list estimator is a collection of $k$ measurable functions
$\hat{\theta}_1,\ldots,\hat{\theta}_k$ from $\mathcal{Y}$ to $\Theta$, whose
values are called \emph{candidates}. Its error is defined as
\begin{equation}
\label{eq:error}
\epsilon=\min_{1\le i\le k}\|\hat{\theta}_i(Y)-\theta\|,
\end{equation}
and its performance is measured by $\E\{\epsilon^2\}$. None of the proofs
below uses the requirement that the candidates lie in $\Theta$, and so all the
lower bounds of this paper hold also for candidates that may take values
outside $\Theta$. When $\Theta$ is closed and convex, the requirement entails
no loss, since replacing a candidate by its Euclidean projection onto $\Theta$
can only reduce its distance from every point of $\Theta$. In the Bayesian
setting, the expectation is with respect to the joint density of
$(\theta,Y)$. In the non-Bayesian (minimax) setting, $\theta$ is a
deterministic unknown parameter in $\Theta$, the expectation is with respect
to $f(\cdot|\theta)$, and one is interested in
$\sup_{\theta\in\Theta}\E_\theta\{\epsilon^2\}$. For $k=1$, $\E\{\epsilon^2\}$ is the
ordinary mean squared error.

For a probability density $g$ on $\reals^d$ with a finite second moment, let
\begin{equation}
\label{eq:Dkg}
D_k(g)=\min_{c_1,\ldots,c_k\in\reals^d}\int_{\reals^d}g(\theta)
\min_{1\le i\le k}\|\theta-c_i\|^2\dd\theta
\end{equation}
denote the minimum mean squared error of a $k$-point quantizer of a random
vector with density $g$; the minimum is attained \cite[Theorem~4.12]{GL00}.
In what follows, $D_k$ will be applied mainly to the posterior $\pi(\cdot|y)$,
and also to the Gaussian density $\phi_1$ of (\ref{eq:phisigma}) and to a few
other densities used as examples.
For a given $y$, the conditional mean squared error
$\E\{\epsilon^2|Y=y\}=\int_{\reals^d}\pi(\theta|y)\min_i\|\hat{\theta}_i(y)-
\theta\|^2\dd\theta$ is the mean squared error of a $k$-point quantizer, with
reproduction points $\hat{\theta}_1(y),\ldots,\hat{\theta}_k(y)$, applied to a
random vector with density $\pi(\cdot|y)$. Thus, the optimal Bayesian $k$-list
estimator is obtained by optimal $k$-point quantization of the posterior, and
its performance is $\E\{D_k(\pi(\cdot|Y))\}$ \cite{ZGSR26} (when $\Theta$ is
closed and convex, the optimal reproduction points may be taken in $\Theta$,
by the projection argument above).

Several of our bounds involve the following operation. For an integer $k\ge1$
and non-negative numbers $a_1,\ldots,a_M$, $M>k$, let
\begin{equation}
\label{eq:Sk}
\Sk(a_1,\ldots,a_M)=\text{the sum of the }M-k\text{ smallest numbers among }
a_1,\ldots,a_M,
\end{equation}
i.e., the sum of all the numbers minus the sum of the $k$ largest ones. We
also write $\Sk\{a_j:~j\in\mathcal{J}\}$ for a finite index set $\mathcal{J}$.
If the numbers $a_j$ are prior weights times likelihoods of $M$ hypotheses,
then the integral of $\Sk$ over the observation is the minimum probability of
error of a decision rule that outputs $k$ of the hypotheses (see Step~1 in the
proof of Theorem~\ref{thm:zz}).

The paper uses a fairly large number of symbols. For the reader's
convenience, the main ones are collected in Table~\ref{tab:notation}, together
with the place where each of them is defined.

\begin{table}[p]
\centering
\footnotesize
\renewcommand{\arraystretch}{0.85}
\begin{tabular}{|l|p{10.6cm}|l|}
\hline
symbol & meaning & defined in\\
\hline
\multicolumn{3}{|l|}{\emph{Model and list estimators}}\\
\hline
$d$, $\Theta$ & dimension of the parameter; parameter set, $\Theta\subseteq\reals^d$ & Sec.~\ref{sec:setup}\\
$\theta$, $Y$ & parameter; observation, taking values in $\mathcal{Y}$ & Sec.~\ref{sec:setup}\\
$f(y|\theta)$, $\mu$ & density of $Y$ given $\theta$; reference measure on $\mathcal{Y}$ & Sec.~\ref{sec:setup}\\
$p$, $f_Y$, $\pi(\theta|y)$ & prior density; marginal density of $Y$; posterior density & Sec.~\ref{sec:setup}\\
$k$ & list size & Sec.~\ref{sec:setup}\\
$\hat{\theta}_1,\ldots,\hat{\theta}_k$ & candidates of a $k$-list estimator & Sec.~\ref{sec:setup}\\
$\epsilon$ & distance between $\theta$ and the nearest candidate & (\ref{eq:error})\\
$\|\cdot\|$, $\omega_d$, $I_d$ & Euclidean norm; volume of the unit ball in $\reals^d$; identity matrix & Sec.~\ref{sec:setup}\\
$\phi_\sigma$, $Q$ & density of $\mathcal{N}(0,\sigma^2I_d)$; standard Gaussian tail function & (\ref{eq:phisigma})\\
$\sigma$ & noise standard deviation (per coordinate) in Gaussian models & Prop.~\ref{prop:gauss}\\
$\tau$, $\gamma$, $\bar{\theta}(y)$ & prior standard deviation; posterior standard deviation; posterior mean (Gaussian model) & Prop.~\ref{prop:gauss}\\
$Z$ & standard Gaussian random vector, $Z\sim\mathcal{N}(0,I_d)$ & Sec.~\ref{sec:gauss}\\
$\Sk(a_1,\ldots,a_M)$ & sum of the $M-k$ smallest among $a_1,\ldots,a_M$ & (\ref{eq:Sk})\\
\hline
\multicolumn{3}{|l|}{\emph{Quantization}}\\
\hline
$D_k(g)$ & minimum mean squared error of a $k$-point quantizer of a density $g$ & (\ref{eq:Dkg})\\
$D_{k,d}$, $D_k$ & $D_k(\phi_1)$ in $\reals^d$; its value for $d=1$ & Sec.~\ref{sec:gauss}\\
$c_1^*,\ldots,c_k^*$ & optimal quantization points of $\mathcal{N}(0,I_d)$ & Prop.~\ref{prop:gauss}\\
\hline
\multicolumn{3}{|l|}{\emph{Information measures}}\\
\hline
$h(g)$ & differential entropy of a density $g$ & Sec.~\ref{sec:entropy}\\
$N_d(g)$, $N(g)$ & entropy power $\mathrm{e}^{2h(g)/d}/(2\pi \mathrm{e})$; the case $d=1$ & Sec.~\ref{sec:entropy}\\
$J(g)$ & Fisher information of a density $g$, computed over all of $\reals^d$ (for $d\ge2$, the trace of the Fisher information matrix) & Sec.~\ref{sec:entropy}\\
$J_{\rm B}$ & Bayesian Fisher information (for $d\ge2$, a trace) & Sec.~\ref{sec:entropy}\\
$\mathcal{A}_i$, $q_i$, $H(q)$ & cells of a partition; their probabilities; entropy of $q$ & Lemma~\ref{lem:mixture}\\
\hline
\multicolumn{3}{|l|}{\emph{List CZZ bounds}}\\
\hline
$M$ & number of hypotheses & Sec.~\ref{subsec:zzscalar}\\
$\Delta$ & spacing of the hypotheses; scale of the lattice in Sec.~\ref{subsec:zzvec} (minimum distance $2\eta\Delta$); minimum distance between test points in Sec.~\ref{sec:testpoints} & Sec.~\ref{subsec:zzscalar}\\
$a$ & anchor (position of the grid of hypotheses) & Sec.~\ref{subsec:zzscalar}\\
$S_{M,k}(y;a,\Delta)$ & $\Sk$ of the $M$ numbers $p(a+j\Delta)f(y|a+j\Delta)$ & (\ref{eq:SMk})\\
$G_{M,k}(\Delta;\sigma)$ & integral of $\Sk$ of $M$ shifted Gaussian densities & (\ref{eq:GMk})\\
$\mathcal{L}$, $\mathcal{V}$ & lattice in $\reals^d$; its Voronoi cell (with part of the boundary removed) & Sec.~\ref{subsec:zzvec}\\
$\eta$, $\bar{\eta}$ & packing radius and covering radius of $\mathcal{L}$ & Sec.~\ref{subsec:zzvec}\\
$\kappa_{\mathcal{L}}$ & packing density of $\mathcal{L}$, $\omega_d\eta^d/\mathrm{vol}(\mathcal{V})$ & Sec.~\ref{subsec:zzvec}\\
$\mathcal{T}$, $S_{\mathcal{T},k}$ & finite set of lattice points; $\Sk$ over the hypotheses $a+\Delta\lambda$, $\lambda\in\mathcal{T}$ & Sec.~\ref{subsec:zzvec}\\
$\mathcal{T}_R$ & lattice points of norm at most $R$ & Lemma~\ref{lem:W}\\
$\mathcal{W}(\Delta)$ & points whose $k$ nearest points of $\Delta\mathcal{L}$ include the origin & Sec.~\ref{subsec:zzvec}\\
$b_k$, $B_k$ & radius of a ball of volume $k\,\mathrm{vol}(\mathcal{V})$; $\bar{\eta}+b_k$ & (\ref{eq:bk})\\
$T_\lambda(z)$, $T_k(z)$ & $2\langle z,\lambda\rangle/\|\lambda\|^2$; the $k$-th largest of these over $\lambda\ne0$ & Sec.~\ref{subsec:zzvec}\\
\hline
\multicolumn{3}{|l|}{\emph{Test-point bounds}}\\
\hline
$\rho$, $\rho_\Delta$ & loss function; its minimum over $\|x\|\ge\Delta/2$ & (\ref{eq:rhoDelta})\\
$\theta_0,\ldots,\theta_{M-1}$, $\alpha$ & test points (also $M$ = number of test points); prior weights on them & Sec.~\ref{sec:testpoints}\\
$P_k(\alpha;\theta_0,\ldots,\theta_{M-1})$ & minimum probability of list error & (\ref{eq:listerror})\\
$\Upsilon_k(y)$ & minimum cost of $k$-point quantization of a discrete measure & Rem.~\ref{rem:exactbayes}\\
$n$, $\bar{y}$ & number of observations; sample mean & Sec.~\ref{subsec:local}\\
$\theta^\circ$ & center of the local neighborhoods & Sec.~\ref{subsec:local}\\
$\mathcal{R}_k(\theta^\circ)$, $\mathcal{R}_k^\circ(\theta^\circ)$ & local asymptotic minimax $k$-list risk with fixed and with shrinking neighborhoods & (\ref{eq:lam}), (\ref{eq:lamshrink})\\
$\beta$ & spacing of the test points in units of $\sigma/\sqrt{n}$ & Sec.~\ref{subsec:local}\\
\hline
\multicolumn{3}{|l|}{\emph{Numerical comparison and discussion}}\\
\hline
$s$, $U$ & noise level and noise in the model $Y=\theta^2+sU$ & (\ref{eq:squaremodel})\\
$\mathrm{SNR}$, $Y_m$, $Z_m$ & signal-to-noise ratio; samples and noise in the frequency model & (\ref{eq:freqmodel})\\
$\mu_m$, $\mu_m'$ & noiseless part of $Y_m$ and its derivative with respect to $\theta$ & Sec.~\ref{sec:numerical}\\
\hline
$\tilde{\theta}(y,\theta)$ & candidate nearest to $\theta$ ($d=1$) & Sec.~\ref{sec:discussion}\\
$\psi$, $\Psi$ & score-type function; its integral against the posterior & Sec.~\ref{sec:discussion}\\
$\xi$, $\varsigma$ & exponent and shift in the Weiss--Weinstein bound & Sec.~\ref{sec:discussion}\\
$t_j$, $\ell_j$ & midpoints and gaps between consecutive candidates & Sec.~\ref{sec:discussion}\\
$f_1(\cdot|\theta)$ & density of one observation & Sec.~\ref{sec:discussion}\\
$J_1(\theta^\circ)$ & Fisher information of one observation & Thm.~\ref{thm:lan}\\
$C_k$ & $\inf_gD_k(g)J(g)$ ($d=1$) & Sec.~\ref{sec:discussion}\\
\hline
\end{tabular}
\caption{Main notation.}
\label{tab:notation}
\end{table}

\section{The Gaussian Location Model}
\label{sec:gauss}

Let $Z\sim\mathcal{N}(0,I_d)$, whose density is $\phi_1$ of
(\ref{eq:phisigma}), and let
\begin{equation}
D_{k,d}=D_k(\phi_1)=\min_{c_1,\ldots,c_k\in\reals^d}\E\left\{\min_{1\le i\le k}
\|Z-c_i\|^2\right\}
\end{equation}
be the minimum mean squared error of a $k$-point quantizer of $Z$
(cf.\ (\ref{eq:Dkg})). For $d=1$, we write
$D_k=D_{k,1}$. The optimal levels can then be computed by the Lloyd--Max
algorithm \cite{Max60,Lloyd82}, and the first few values are given in
Table~\ref{tab:Dk}. In particular, $D_1=1$ and $D_2=1-2/\pi$, and as
$k\to\infty$, $k^2D_k\to\sqrt{3}\pi/2$, by the Panter--Dite formula
\cite{PD51}. For $d=2$, $D_{1,2}=2$ and $D_{2,2}=2-2/\pi\approx1.3634$, attained
by two points at $\pm\sqrt{2/\pi}$ along one axis. More generally,
$D_{2,d}=d-1+D_2$: the two cells of a $2$-point quantizer are half-spaces
separated by a hyperplane with a unit normal $\mathbf{e}$; the component of $Z$
orthogonal to $\mathbf{e}$ is independent of $\langle \mathbf{e},Z\rangle$, and hence of the
cell, so that it contributes at least $d-1$ to the mean squared error,
whatever the reproduction points are, with equality when they lie on the line
spanned by $\mathbf{e}$, while the component along $\mathbf{e}$ contributes at least $D_2$. For $k=3$ and $k=4$, the
best configurations that we know of are the vertices of a regular triangle
and of a square (the latter being the product of two optimal scalar
$2$-level quantizers), which give $D_{3,2}\le2-27/(8\pi)\approx0.9257$ and
$D_{4,2}\le2-4/\pi\approx0.7268$; the Lloyd algorithm on a fine grid, with
several random initializations, converges to these configurations.

\begin{table}[t]
\centering
\begin{tabular}{|c|l|c|c|}
\hline
$k$ & optimal levels $c_i^*$ & $D_k$ & $k^2D_k$\\
\hline
1 & $0$ & 1.000000 & 1.0000\\
2 & $\pm0.797885$ & 0.363380 & 1.4535\\
3 & $0,\pm1.224006$ & 0.190174 & 1.7116\\
4 & $\pm0.452780,\pm1.510418$ & 0.117482 & 1.8797\\
5 & $0,\pm0.764568,\pm1.724147$ & 0.079941 & 1.9985\\
\hline
\end{tabular}
\caption{Optimal $k$-level quantization of $\mathcal{N}(0,1)$, computed by the
Lloyd--Max algorithm: the levels, the minimum mean squared error $D_k$, and
the normalized value $k^2D_k$, whose limit is $\sqrt{3}\pi/2\approx2.7207$.}
\label{tab:Dk}
\end{table}

\begin{proposition}
\label{prop:gauss}
Let $\Theta=\reals^d$ and $Y=\theta+\sigma Z$, where $Z\sim\mathcal{N}(0,I_d)$ and
$\sigma>0$. Then
\begin{equation}
\inf_{\hat{\theta}_1,\ldots,\hat{\theta}_k}\sup_{\theta\in\reals^d}
\E_\theta\{\epsilon^2\}=\sigma^2D_{k,d},
\end{equation}
where the infimum is over all $k$-list estimators, including randomized ones.
The infimum is attained by the list $\hat{\theta}_i(Y)=Y-\sigma c_i^*$,
$i=1,\ldots,k$, where $c_1^*,\ldots,c_k^*$ achieve the minimum in the
definition of $D_k(\phi_1)$.
\end{proposition}

\begin{proof}
For the list $\hat{\theta}_i(Y)=Y-\sigma c_i^*$, we have
$\E_\theta\{\epsilon^2\}=\E\{\min_i\|\sigma Z-\sigma c_i^*\|^2\}=\sigma^2D_{k,d}$
for every $\theta$. Conversely, the maximum risk of any list is at least its
Bayes risk under the prior $\mathcal{N}(0,\tau^2I_d)$, $\tau>0$. Under this
prior, the posterior is $\mathcal{N}(\bar{\theta}(y),\gamma^2I_d)$, where
$\bar{\theta}(y)=\tau^2y/(\sigma^2+\tau^2)$ and
$\gamma^2=\sigma^2\tau^2/(\sigma^2+\tau^2)$ does not depend on $y$. Hence, for a
deterministic list and every $y$, $\E\{\epsilon^2|Y=y\}\ge
D_k(\pi(\cdot|y))=\gamma^2D_{k,d}$, since $D_k$ is invariant to translations and
scales quadratically. A randomized list is a deterministic list given the
value of its randomization variable, which is independent of $(\theta,Y)$, and
so the same bound holds for it. Thus, the maximum risk of every list is at
least $\gamma^2D_{k,d}$, and letting $\tau\to\infty$ completes the proof.
\end{proof}

\begin{remark}
For $n$ independent observations, each distributed as in
Proposition~\ref{prop:gauss}, the sample mean is sufficient, and the minimax
value becomes $\sigma^2D_{k,d}/n$. For a bounded $\Theta$, the minimax value can
only be smaller. Local versions of this statement are given in
Subsection~\ref{subsec:local} (Remark~\ref{rem:localgauss}). For $d=1$, a list
of size $k$ is thus worth a factor of $D_k$ in the mean squared error (e.g.,
$D_2\approx0.363$).
\end{remark}

\section{An Entropy-Power Bound and a List Van Trees Bound}
\label{sec:entropy}

For a probability density $g$ on $\reals^d$, let
\begin{equation}
h(g)=-\int_{\reals^d}g(\theta)\ln g(\theta)\dd\theta
\end{equation}
denote its differential entropy (with the convention $0\ln0=0$), whenever the
integral exists, i.e., whenever the positive and the negative parts of the
integrand do not both have infinite integrals. When $h(g)$ is finite, the
entropy power of $g$ is
\begin{equation}
N_d(g)=\frac{\mathrm{e}^{2h(g)/d}}{2\pi \mathrm{e}},
\end{equation}
and for $d=1$, we write $N(g)=N_1(g)$. The Fisher information is defined for densities
$g$ such that $\sqrt{g}$ belongs to the Sobolev space $W^{1,1}_{\rm
loc}(\reals^d)$. In the notation $W^{m,p}_{\rm loc}$, the first superscript, $m=1$, is the order
of the weak derivatives involved (here, only the weak gradient), the second
superscript, $p=1$, is the integrability exponent ($L^1$), and the subscript
${\rm loc}$ indicates that integrability is required only on compact subsets of
$\reals^d$. Thus, $u\in W^{1,1}_{\rm loc}(\reals^d)$ means that $u$ and its weak
gradient\footnote{A locally integrable vector field $v$ is the weak gradient
of a locally integrable function $u$ if $\int_{\reals^d}u(\theta)\nabla\chi(\theta)
\dd\theta=-\int_{\reals^d}v(\theta)\chi(\theta)\dd\theta$ for every smooth, compactly
supported function $\chi$ \cite[Chapter~6]{LL01}. For $d=1$, $u\in W^{1,1}_{\rm
loc}(\reals)$ if and only if $u$ coincides almost everywhere with a locally
absolutely continuous function. For example, $|x|$ has the weak derivative
$\mathrm{sign}(x)$, and so the Laplace density has finite Fisher information,
whereas the indicator function of an interval is not weakly differentiable
on $\reals$.} $\nabla u$ are both locally integrable on $\reals^d$. For
$u=\sqrt{g}$, the local integrability of $u$ itself is automatic, since, by the
Cauchy--Schwarz inequality, $\int_C\sqrt{g(\theta)}\dd\theta\le(\mathrm{vol}(C))^{1/2}$ for every
compact set $C$. When $\sqrt{g}\in W^{1,1}_{\rm loc}(\reals^d)$, the Fisher
information of $g$ is
\begin{equation}
J(g)=4\int_{\reals^d}\|\nabla\sqrt{g(\theta)}\|^2\dd\theta,
\end{equation}
where $\nabla$ denotes the weak gradient, and otherwise, $J(g)=\infty$. Where
$g$ is differentiable and positive, the integrand equals
$\|\nabla g(\theta)\|^2/g(\theta)$, and $J(g)$ is the trace of the Fisher
information matrix of the location family $\{g(\cdot-t)\}_{t\in\reals^d}$.

The posterior $\pi(\cdot|y)$ is regarded as a density on all of $\reals^d$,
which vanishes outside $\Theta$. For the differential entropy and for second
moments, this is merely a convention. For the Fisher information, however,
it is essential that $J(g)$ be computed over all of $\reals^d$, across the
boundary of the support of $g$. For example, for the uniform density on
$[0,1]$, the integral defining $J(g)$ over the open interval $(0,1)$ vanishes,
whereas over $\reals$, the density has jumps at $0$ and $1$, and $J(g)=\infty$,
in accordance with Stam's inequality (F2) below.

We use two standard facts.
\begin{enumerate}
\item[(F1)] (Maximum entropy \cite{CT06}.) If $g$ has a finite second moment,
then $\int_{\reals^d}g(\theta)\|\theta-\vartheta\|^2\dd\theta\ge dN_d(g)$ for every
$\vartheta\in\reals^d$, with equality if and only if $g$ is an isotropic
Gaussian density centered at $\vartheta$.
\item[(F2)] (Stam's inequality \cite{Stam59,Carlen91,DCT91}.) If $g$ has a
finite second moment, a finite differential entropy and $J(g)<\infty$, then $N_d(g)J(g)\ge d$, with equality
if and only if $g$ is an isotropic Gaussian density.
\end{enumerate}
For $d=1$, (F2) is stronger than the Cram\'er--Rao bound
$\mathrm{Var}\{X\}\ge1/J(g)$ for the location family of a random variable $X$
with density $g$, since $N(g)\le\mathrm{Var}\{X\}$ by (F1). A short proof of the
inequality in (F2) is given in Appendix~\ref{app:stam}.

\begin{lemma}
\label{lem:mixture}
Let $g$ be a probability density on $\reals^d$ with $h(g)$ finite and a
finite second moment, and let $\mathcal{A}_1,\ldots,\mathcal{A}_k$ be a
partition of $\reals^d$ into Borel sets. Let $q_i=\int_{\mathcal{A}_i}g(\theta)\dd\theta$, and
for every $i$ with $q_i>0$, let
$g_i(\theta)=g(\theta)1\{\theta\in\mathcal{A}_i\}/q_i$. Then
\begin{equation}
h(g)=H(q)+\sum_{i:q_i>0}q_ih(g_i),
\end{equation}
where $H(q)=-\sum_{i:q_i>0}q_i\ln q_i\le\ln k$, and all the terms are finite.
\end{lemma}

\begin{proof}
On $\mathcal{A}_i$, $g=q_ig_i$, and so
$-\int_{\mathcal{A}_i}g(\theta)\ln g(\theta)\dd\theta=-q_i\ln q_i+q_ih(g_i)$. (Since $h(g)$ is finite and
$g$ has a finite second moment, $g\ln g$ is integrable, which justifies the
split.) Hence each of the integrals on the left-hand side is finite, and so
is $h(g_i)$ for every $i$ with $q_i>0$. The inequality $H(q)\le\ln k$ is standard.
\end{proof}

\begin{theorem}
\label{thm:entropy}
Assume that $\E\{\|\theta\|^2\}<\infty$ and that $h(\pi(\cdot|y))$ is finite
for $f_Y$-almost every $y$. Then, for every $k$-list estimator,
\begin{equation}
\label{eq:entropy}
\E\{\epsilon^2\}\ge\frac{d}{k^{2/d}}\E\left\{N_d(\pi(\cdot|Y))\right\}.
\end{equation}
\end{theorem}

The function $y\mapsto h(\pi(\cdot|y))$ is measurable, by Tonelli's theorem
(which states that, for a non-negative measurable function on a product of
two $\sigma$-finite measure spaces, the integral over one variable is a
measurable function of the other, and the iterated integrals, in either order,
coincide with the double integral, without any integrability assumption
\cite[Theorem~1.12]{LL01}) applied to the positive and negative parts of
$-\pi(\theta|y)\ln\pi(\theta|y)$, and hence the right-hand side of
(\ref{eq:entropy}) is well defined.

\begin{proof}
Since $\E\{\|\theta\|^2\}<\infty$, the posterior $\pi(\cdot|y)$ has a finite
second moment for $f_Y$-almost every $y$. Fix such a $y$ for which, in
addition, $h(\pi(\cdot|y))$ is finite. Let $\mathcal{A}_1,\ldots,\mathcal{A}_k$
be the nearest-neighbor cells of the candidates
$\hat{\theta}_1(y),\ldots,\hat{\theta}_k(y)$, with ties broken in favor of the
smallest index, i.e., $\mathcal{A}_i$ is the set of $\theta$ for which $i$ is
the smallest index attaining $\min_j\|\hat{\theta}_j(y)-\theta\|$. Let $q_i$ and
$g_i$ be as in Lemma~\ref{lem:mixture} with $g=\pi(\cdot|y)$. Then
\begin{align}
\E\{\epsilon^2|Y=y\}&=\sum_{i:q_i>0}q_i\int_{\reals^d}g_i(\theta)
\|\theta-\hat{\theta}_i(y)\|^2\dd\theta\nonumber\\
&\ge d\sum_{i:q_i>0}q_i\frac{\mathrm{e}^{2h(g_i)/d}}{2\pi \mathrm{e}}\nonumber\\
&\ge\frac{d}{2\pi \mathrm{e}}\exp\left\{\frac{2}{d}\sum_{i:q_i>0}q_ih(g_i)\right\}
\nonumber\\
&=\frac{d}{2\pi \mathrm{e}}\exp\left\{\frac{2}{d}[h(\pi(\cdot|y))-H(q)]\right\}
\nonumber\\
&\ge\frac{d}{k^{2/d}}N_d(\pi(\cdot|y)),
\end{align}
where the first inequality is by (F1), the second is by Jensen's inequality
and the convexity of the exponential function, the equality is by
Lemma~\ref{lem:mixture}, and the last inequality is since $H(q)\le\ln k$.
Taking the expectation with respect to $Y$ completes the proof.
\end{proof}

\begin{remark}[Relation to the Shannon lower bound]
\label{rem:slb}
Since $\E\{\epsilon^2|Y=y\}$ is the distortion of a $k$-point quantizer of
$\pi(\cdot|y)$, i.e., of a code of rate at most $\ln k$, the per-$y$ bound in
the proof is the Shannon lower bound \cite{Shannon59,Berger71} for squared
error distortion, applied to the posterior. For $k=1$, (\ref{eq:entropy})
reads $\E\{\|\theta-\hat{\theta}(Y)\|^2\}\ge d\E\{N_d(\pi(\cdot|Y))\}$, which
is the estimation counterpart of Fano's inequality \cite[Theorem~8.6.6]{CT06},
in a slightly stronger form: the latter is stated with $\E\{N_d\}$ replaced by
$\mathrm{e}^{2h(\theta|Y)/d}/(2\pi \mathrm{e})$, which is smaller by Jensen's inequality. The
proof above makes the list interpretation explicit: the index of the
candidate nearest to $\theta$ is side information that takes at most $k$
values. A $k$-list estimator, together with this index, is an ordinary
estimator that has access to this side information, which can reduce the
differential entropy of the posterior by no more than $\ln k$ nats on the
average, i.e., by $(\ln k)/d$ nats per coordinate.
\end{remark}

Other information-theoretic lower bounds on the Bayes risk, in terms of
mutual information, small-ball probabilities and differential entropy, are
derived in \cite{XR17}; the lower bounds of \cite{ZGSR26} for the
decentralized benchmark are also expressed in terms of small-ball behavior.

When the posterior is close to an isotropic Gaussian density, its entropy
power is close to its variance per coordinate, and (\ref{eq:entropy}) shows
that a list of size $k$ can reduce the mean squared error by a factor of at
most about $k^{2/d}$, which is small for large $d$. The bound is, however,
loose for anisotropic posteriors. For a Gaussian posterior with covariance
matrix $\Sigma$, $dN_d=d\det(\Sigma)^{1/d}$ is $d$ times the geometric mean of
the eigenvalues, whereas the mean squared error is governed by their sum. For
example, for $d=10$, $k=2$ and the posterior $\mathcal{N}(0,\mathrm{diag}(1,
0.01,\ldots,0.01))$, the minimum mean squared error is $1.09$, the
$2$-list that places its candidates at $\pm\sqrt{2/\pi}$ along the first
axis achieves $(1-2/\pi)+0.09\approx0.453$, whereas the right-hand side of
(\ref{eq:entropy}) is only $\approx0.138$. Thus, a list can be very useful even
for a unimodal posterior in high dimension, when the uncertainty is
concentrated in a few directions.

Under condition (R1) of Corollary~\ref{cor:vt} below, we define the Bayesian
Fisher information
\begin{equation}
J_{\rm B}=\E\left\{\left\|\nabla_\theta\ln[p(\theta)f(Y|\theta)]\right\|^2
\right\},
\end{equation}
where $\nabla_\theta\ln[p(\theta)f(y|\theta)]$ stands for
$2\nabla_\theta\sqrt{p(\theta)f(y|\theta)}/\sqrt{p(\theta)f(y|\theta)}$ wherever
$p(\theta)f(y|\theta)>0$ (the expectation does not involve the set where it
vanishes). Where $p(\theta)f(y|\theta)$ is positive and differentiable,
this coincides with the usual gradient of the logarithm, by the chain rule
$\nabla u=2\sqrt{u}\,\nabla\sqrt{u}$; the square-root form is used because
(R1) guarantees only that $\sqrt{p(\theta)f(y|\theta)}$ is weakly
differentiable, and not that $p(\theta)f(y|\theta)$ or its logarithm is.

\begin{corollary}[List Van Trees bound]
\label{cor:vt}
In addition to the assumptions of Theorem~\ref{thm:entropy}, assume that:
\begin{enumerate}
\item[(R1)] for $f_Y$-almost every $y$, the function
$\theta\mapsto\sqrt{p(\theta)f(y|\theta)}$ belongs to $W^{1,1}_{\rm
loc}(\reals^d)$ (for $d=1$: it is locally absolutely continuous on $\reals$);
\item[(R2)] $J_{\rm B}<\infty$.
\end{enumerate}
Then, for every $k$-list estimator,
\begin{equation}
\label{eq:vt}
\E\{\epsilon^2\}\ge\frac{d}{k^{2/d}}\E\left\{\frac{d}{J(\pi(\cdot|Y))}\right\}
\ge\frac{d^2}{k^{2/d}J_{\rm B}}.
\end{equation}
\end{corollary}

\begin{proof}
Since $p(\theta)f(y|\theta)=f_Y(y)\pi(\theta|y)$, by (R1),
$\sqrt{\pi(\cdot|y)}\in W^{1,1}_{\rm loc}(\reals^d)$ for $f_Y$-almost every $y$,
with $2\nabla\sqrt{\pi(\theta|y)}/\sqrt{\pi(\theta|y)}=\nabla_\theta\ln[p(\theta)
f(y|\theta)]$ wherever $\pi(\theta|y)>0$. Moreover, the weak gradient of a
function in $W^{1,1}_{\rm loc}(\reals^d)$ vanishes almost everywhere on the set
where the function vanishes \cite[Theorem~6.19]{LL01}. Therefore,
\begin{equation}
J(\pi(\cdot|y))=\int_{\reals^d}\pi(\theta|y)\left\|\nabla_\theta\ln[p(\theta)
f(y|\theta)]\right\|^2\dd\theta,
\end{equation}
and taking the expectation with respect to $Y$ gives
$\E\{J(\pi(\cdot|Y))\}=J_{\rm B}$. By (R2), $J(\pi(\cdot|y))<\infty$ for
$f_Y$-almost every $y$. The first inequality in (\ref{eq:vt}) now follows from
(\ref{eq:entropy}) and (F2), and the second one follows from Jensen's
inequality and the convexity of the function $x\mapsto1/x$ on $(0,\infty)$.
\end{proof}

We call Corollary~\ref{cor:vt} the list Van Trees bound because for $k=1$
and $d=1$, its right-most side is the Van Trees inequality \cite{VanTrees68};
for $d\ge2$, $d^2/J_{\rm B}$ is weaker than the trace of the inverse Bayesian
information matrix, and like (\ref{eq:entropy}), it is loose for anisotropic
problems. In the setting of Proposition~\ref{prop:gauss} with the prior
$\mathcal{N}(0,\tau^2I_d)$, the posterior is $\mathcal{N}(\bar{\theta}(y),
\gamma^2I_d)$, and (\ref{eq:entropy}) and both bounds in (\ref{eq:vt}) equal
$d\gamma^2/k^{2/d}$; letting $\tau\to\infty$, the minimax value is at least
$d\sigma^2/k^{2/d}$, as compared to the exact value $\sigma^2D_{k,d}$.

\begin{remark}[Regularity conditions]
Theorem~\ref{thm:entropy} requires no smoothness of the model or of the
prior; regularity enters only through Stam's inequality, applied to the
posterior for each $y$, and (R1)--(R2) are essentially the conditions of the
Van Trees inequality in the form of \cite{GL95}. No interchange of
differentiation and integration and no unbiasedness are needed. Since (R1) is
imposed on all of $\reals^d$, it requires $p(\theta)f(y|\theta)$ to vanish on
the boundary of $\Theta$ (for $d\ge2$, in the sense of traces): for a uniform
prior on an interval, $J(\pi(\cdot|y))=\infty$ and the bound is void. For
minimax bounds over a bounded $\Theta$, one may use a prior that vanishes
smoothly at the boundary, such as a $\cos^2$-shaped prior, as is customary
\cite{GL95}. A sufficient condition for (R1) is that $\sqrt{p}\in W^{1,1}_{\rm
loc}(\reals^d)$ and that $\theta\mapsto\sqrt{f(y|\theta)}$ be continuously
differentiable on an open set $\mathcal{O}$ containing the closure of the
support of $p$: with a smooth function $\chi$ that equals $1$ near the closure
of the support of $p$ and vanishes near the complement of $\mathcal{O}$
(smooth Urysohn lemma), $\sqrt{p f}=\sqrt{p}\cdot\chi\sqrt{f}$ is the product
of a function in $W^{1,1}_{\rm loc}(\reals^d)$ and a continuously
differentiable function. The bounds of Sections~\ref{sec:zz}
and~\ref{sec:testpoints} require no regularity conditions at all.
\end{remark}

\begin{remark}[Equality conditions]
In the proof of Theorem~\ref{thm:entropy}, the three inequalities are
equalities if and only if, respectively, every $g_i$ with $q_i>0$ is
isotropic Gaussian with mean $\hat{\theta}_i(y)$, the entropies $h(g_i)$ are
equal, and $q_i=1/k$ for all $i$. For $k=1$, (\ref{eq:entropy}) is thus
attained if and only if the posterior is almost surely isotropic Gaussian and
$\hat{\theta}_1(y)$ is its mean, and the right-most side of (\ref{eq:vt}) if,
in addition, $J(\pi(\cdot|y))$ does not depend on $y$. For $k\ge2$,
(\ref{eq:entropy}) is never attained: either $q_i=1$ for some $i$, and then
$H(q)=0<\ln k$, or some $g_i$ with $0<q_i<1$ vanishes outside a half-space,
and then it is not Gaussian.
\end{remark}

\begin{example}[Asymptotic tightness for separated modes]
\label{ex:mixture}
Let $d=1$, and let $g$ be an equal-weight mixture of $k$ Gaussian densities
with unit variance and means that are far apart from each other. When $k$ candidates are placed at the means, each cell contains
essentially one entire component, so that every inequality in the proof of
Theorem~\ref{thm:entropy} is nearly an equality. Accordingly, both $D_k(g)$
and $N(g)/k^2$ tend to $1$ as the separation grows. The Fisher
information, on the other hand, is a local quantity: the Fisher information
of a mixture of well separated components tends to that of a single
component, $1$, so that $1/(k^2J(g))\to1/k^2$.
Table~\ref{tab:separated} demonstrates this for equally spaced means. Thus,
the entropy-power bound is nearly tight in this multimodal (ambiguity) regime, where list estimation is most useful.
\end{example}

\begin{table}[t]
\centering
\begin{tabular}{|c|c|c|c|c|}
\hline
list size $k$ & spacing of the means & $D_k(g)$ & $N(g)/k^2$ &
$1/(k^2J(g))$\\
\hline
2 & 6 & 0.99541 & 0.99233 & 0.25970\\
2 & 10 & 1.00000 & 1.00000 & 0.25001\\
2 & 16 & 1.00000 & 1.00000 & 0.25000\\
3 & 6 & 0.99389 & 0.98979 & 0.11694\\
3 & 10 & 1.00000 & 1.00000 & 0.11111\\
3 & 16 & 1.00000 & 1.00000 & 0.11111\\
\hline
\end{tabular}
\caption{Example~\ref{ex:mixture}: the density $g$ is an equal-weight mixture
of $k$ unit-variance Gaussian densities with equally spaced means ($d=1$).
The minimum $k$-point quantization error $D_k(g)$, computed by the Lloyd
algorithm on a fine grid, is compared with the entropy-power bound
$N(g)/k^2$ and the Fisher-information bound $1/(k^2J(g))$. All entries are
rounded to five decimal digits.}
\label{tab:separated}
\end{table}

\section{List Chazan--Zakai--Ziv Bounds}
\label{sec:zz}

In this section, we extend the CZZ bound \cite{ZZ69,CZZ75} to list
estimators. We first assume $d=1$, and then extend the results to a general
dimension in Subsection~\ref{subsec:zzvec}.

\subsection{Scalar Parameters}
\label{subsec:zzscalar}

Let $d=1$. For an integer $M\ge k+1$, a spacing $\Delta>0$, an anchor
$a\in\reals$ and $y\in\mathcal{Y}$, consider the $M$ equally spaced points
$a+j\Delta$, $j=0,1,\ldots,M-1$, and let
\begin{equation}
\label{eq:SMk}
S_{M,k}(y;a,\Delta)=\Sk\left\{p(a+j\Delta)f(y|a+j\Delta):~0\le j\le M-1
\right\},
\end{equation}
with $\Sk$ defined in (\ref{eq:Sk}). The anchor ranges over all of $\reals$,
and points $a+j\Delta\notin\Theta$ contribute zero, by the convention of
Section~\ref{sec:setup}.

\begin{theorem}
\label{thm:zz}
For every $k$-list estimator, every $\Delta>0$ and every integer $M\ge k+1$,
\begin{equation}
\label{eq:zzprob}
\Prob\{\epsilon\ge\Delta/2\}\ge\frac{1}{M-1}\int_{\reals}\dd a\int_{\mathcal{Y}}
\dd\mu(y)\,S_{M,k}(y;a,\Delta),
\end{equation}
and consequently,
\begin{equation}
\label{eq:zz}
\E\{\epsilon^2\}\ge\int_0^\infty\frac{\Delta}{2}\sup_{M\ge k+1}\left[
\frac{1}{M-1}\int_{\reals}\dd a\int_{\mathcal{Y}}\dd\mu(y)\,S_{M,k}(y;a,\Delta)
\right]\dd\Delta.
\end{equation}
\end{theorem}

\begin{proof}
\emph{Roadmap.} The starting point is the identity
\begin{equation}
\label{eq:tail}
\E\{\epsilon^2\}=\int_0^\infty2t\Prob\{\epsilon\ge t\}\dd t
=\int_0^\infty\frac{\Delta}{2}\Prob\{\epsilon\ge\Delta/2\}\dd\Delta,
\end{equation}
by which (\ref{eq:zz}) follows from (\ref{eq:zzprob}). To prove
(\ref{eq:zzprob}) for fixed $\Delta$ and $M$, we convert the list estimator into
a decision rule for an auxiliary hypothesis testing problem, such that every
error of the decision rule forces $\epsilon\ge\Delta/2$. Since no decision rule
outperforms the optimal one, whose error probability is explicit, this lower
bounds $\Prob\{\epsilon\ge\Delta/2\}$.

\emph{The auxiliary testing problem.} For an anchor $a\in\reals$, consider the
$M$ hypotheses $\theta_j=a+j\Delta$, $j=0,1,\ldots,M-1$, with prior weights
proportional to $p(\theta_0),\ldots,p(\theta_{M-1})$, where under the $j$-th
hypothesis, $Y\sim f(\cdot|\theta_j)$. A decision rule is a mapping
$\mathcal{D}$ that assigns to every $y\in\mathcal{Y}$ a set $\mathcal{D}(y)$ of
at most $k$ indices from $\{0,1,\ldots,M-1\}$, and it errs if the index of
the true hypothesis is not in $\mathcal{D}(y)$. The total weight of its errors
is
\begin{equation}
\label{eq:Sigma}
\Pi_{\mathcal{D}}(a)=\sum_{j=0}^{M-1}p(\theta_j)\int_{\mathcal{Y}}
f(y|\theta_j)1\{j\notin\mathcal{D}(y)\}\dd\mu(y).
\end{equation}

\emph{Step 1: no decision rule beats the optimal one.} For every $y$, the
complement of $\mathcal{D}(y)$ contains at least $M-k$ indices, and all the
numbers $p(\theta_j)f(y|\theta_j)$ are non-negative. Hence, the sum of these
numbers over $j\notin\mathcal{D}(y)$ is at least the sum of the $M-k$ smallest
ones, which is $S_{M,k}(y;a,\Delta)$. (Equality is achieved by the optimal
rule, which outputs the $k$ indices with the largest values of
$p(\theta_j)f(y|\theta_j)$.) Integrating over $y$, every decision rule
satisfies
\begin{equation}
\label{eq:Sigmalower}
\Pi_{\mathcal{D}}(a)\ge\int_{\mathcal{Y}}S_{M,k}(y;a,\Delta)\dd\mu(y).
\end{equation}

\emph{Step 2: a decision rule induced by the list estimator.} Partition the
real line into the cells
\begin{equation}
\mathcal{C}_0=(-\infty,\theta_0+\Delta/2),\quad
\mathcal{C}_j=[\theta_j-\Delta/2,\theta_j+\Delta/2),~1\le j\le M-2,\quad
\mathcal{C}_{M-1}=[\theta_{M-1}-\Delta/2,\infty),
\end{equation}
and let $\mathcal{D}_a(y)$ be the set of indices $j$ for which $\mathcal{C}_j$
contains at least one candidate. Since each candidate lies in exactly one
cell, $\mathcal{D}_a(y)$ contains at most $k$ indices, and so $\mathcal{D}_a$ is
a legitimate decision rule, to which (\ref{eq:Sigmalower}) applies. We denote
$\Pi(a)=\Pi_{\mathcal{D}_a}(a)$.

\emph{Step 3: every error of $\mathcal{D}_a$ forces a large estimation error.}
Let the true parameter be $\theta_j$, and suppose that
$j\notin\mathcal{D}_a(y)$, i.e., no candidate lies in $\mathcal{C}_j$. For $1\le
j\le M-2$, this means that no candidate lies in $[\theta_j-\Delta/2,
\theta_j+\Delta/2)$; for $j=0$, that all candidates are $\ge\theta_j+\Delta/2$;
and for $j=M-1$, that all candidates are $<\theta_j-\Delta/2$. In all three
cases, $\epsilon\ge\Delta/2$, and the condition involves the anchor $a$ only
through $\theta_j$.

\emph{Step 4: from a fixed grid to the original estimation problem.} To pass
from one grid to the continuous prior $p$, we integrate $\Pi(a)$ over the
anchor $a$, i.e., slide the grid over the real line. By Step~3, the $j$-th term in (\ref{eq:Sigma}) (with
$\mathcal{D}=\mathcal{D}_a$) is a function of $\theta_j=a+j\Delta$ only, and the
substitution $\theta=a+j\Delta$ turns its integral over $a$ into the
probability, under the original model, of the corresponding event in
Step~3, with the true parameter $\theta$ drawn from $p$. Therefore,
\begin{equation}
\label{eq:Sigmaint}
\int_{\reals}\Pi(a)\dd a=(M-2)\Prob(E_0)+\Prob(E_+)+\Prob(E_-),
\end{equation}
where
\begin{align}
E_0&=\{\text{no candidate lies in }[\theta-\Delta/2,\theta+\Delta/2)\},\\
E_+&=\{\text{all candidates are}\ge\theta+\Delta/2\},\\
E_-&=\{\text{all candidates are}<\theta-\Delta/2\}.
\end{align}
Each of these events is contained in $\{\epsilon\ge\Delta/2\}$, and $E_+$ and
$E_-$ are disjoint. Hence, $\Prob(E_0)\le\Prob\{\epsilon\ge\Delta/2\}$ and
$\Prob(E_+)+\Prob(E_-)\le\Prob\{\epsilon\ge\Delta/2\}$, and (\ref{eq:Sigmaint})
gives
\begin{equation}
\label{eq:Sigmaupper}
\int_{\reals}\Pi(a)\dd a\le(M-1)\Prob\{\epsilon\ge\Delta/2\}.
\end{equation}

\emph{Conclusion.} Integrating (\ref{eq:Sigmalower}), with
$\mathcal{D}=\mathcal{D}_a$, over $a$ and combining with
(\ref{eq:Sigmaupper}) yields (\ref{eq:zzprob}).
\end{proof}

\begin{remark}[Relation to known bounds]
For $k=1$ and $M=2$, $S_{2,1}(y;a,\Delta)=\min\{p(a)f(y|a),p(a+\Delta)
f(y|a+\Delta)\}$, and (\ref{eq:zzprob}) is the CZZ bound \cite{CZZ75}. For
$k=1$ and $M>2$, it is an $M$-ary Ziv--Zakai bound of the type introduced by
Bell \cite{Bell95} and studied further in \cite{JDC24}. In \cite{Merhav12}, an
estimator followed by rounding to the nearest of $M$ equally spaced grid
points is viewed as an $M$-ary detector, and integration over the position of
the grid relates its error probability to $\Prob\{\epsilon\ge\Delta/2\}$; there,
$\Delta$ and $M$ are exponential in the observation time, and the bounds are on
large deviations exponents rather than on the mean squared error. Step~2
above is the list counterpart of this rounding. The half-line cells
$\mathcal{C}_0$ and $\mathcal{C}_{M-1}$ produce the factor $1/(M-1)$ instead of
$1/M$, because the corresponding events $E_+$ and $E_-$ are disjoint; for
$k=1$ and $M=2$, two cells of length $\Delta$ in place of the half-lines would
lose a factor of $2$ in (\ref{eq:zzprob}). Finally, for $k=1$, the bound can be
improved by \emph{valley filling} \cite{BT74,BSEV97}, i.e., by replacing the
lower bound on $\Prob\{\epsilon\ge\Delta/2\}$, as a function of $\Delta$, by its
smallest non-increasing majorant; we do not pursue such refinements here.
\end{remark}

We next evaluate the bound for the Gaussian location model $Y=\theta+\sigma
Z$, $Z\sim\mathcal{N}(0,1)$, in which $f(y|\theta)=\phi_\sigma(y-\theta)$, where
$\phi_\sigma(u)=\mathrm{e}^{-u^2/(2\sigma^2)}/\sqrt{2\pi\sigma^2}$ is the
$\mathcal{N}(0,\sigma^2)$ density (\ref{eq:phisigma}) with $d=1$. With a flat
prior, the numbers $p(a+j\Delta)f(y|a+j\Delta)$ in (\ref{eq:SMk}) are then
proportional to $\phi_\sigma(y-a-j\Delta)$, which motivates the following
definition: for $\sigma>0$, $\Delta>0$ and $M\ge k+1$, let
\begin{equation}
\label{eq:GMk}
G_{M,k}(\Delta;\sigma)=\int_{\reals}\Sk\left\{\phi_\sigma(y-j\Delta):~0\le j\le
M-1\right\}\dd y.
\end{equation}

\begin{lemma}
\label{lem:largeM}
For every $\Delta>0$, $\sigma>0$, $k\ge1$ and $M\ge k+1$,
\begin{equation}
\label{eq:Gexact}
G_{M,k}(\Delta;\sigma)=2(M-k)Q\left(\frac{k\Delta}{2\sigma}\right).
\end{equation}
In particular, $G_{M,k}(\Delta;\sigma)/(M-1)$ is non-decreasing in $M$, and it
tends to $2Q(k\Delta/(2\sigma))$ as $M\to\infty$.
\end{lemma}

\begin{proof}
Since $\int_{\reals}\sum_{j=0}^{M-1}\phi_\sigma(y-j\Delta)\dd y=M$, we have
$G_{M,k}(\Delta;\sigma)=M-\sum_{j=0}^{M-1}v_j$, where
$v_j=\int_{\mathcal{I}_j}\phi_\sigma(y-j\Delta)\dd y$, and $\mathcal{I}_j$ is
the set of $y$ for which $\phi_\sigma(y-j\Delta)$ is among the $k$ largest of
the $M$ numbers (ties occur on a set of Lebesgue measure zero). Since
$\phi_\sigma$ is a decreasing function of $|u|$, $\mathcal{I}_j$ is the set of
$y$ for which $j\Delta$ is among the $k$ grid points nearest to $y$. Let
$y>j\Delta$ and $r=y-j\Delta$. The grid points that are strictly closer to $y$
than $j\Delta$ are those in the open interval $(j\Delta,j\Delta+2r)$. If
$j\ge M-k$, there are at most $M-1-j\le k-1$ grid points to the right of
$j\Delta$, and so $y\in\mathcal{I}_j$. If $j\le M-1-k$, then $y\in\mathcal{I}_j$
when $2r<k\Delta$, since there are then at most $k-1$ such points, and
$y\notin\mathcal{I}_j$ when $2r>k\Delta$, since the points
$(j+1)\Delta,\ldots,(j+k)\Delta$ then all belong to this interval. The case
$y<j\Delta$ is symmetric. Thus, up to a set of measure zero,
$\mathcal{I}_j$ is the open interval whose left endpoint is $j\Delta-k\Delta/2$
if $j\ge k$ and $-\infty$ otherwise, and whose right endpoint is
$j\Delta+k\Delta/2$ if $j\le M-1-k$ and $+\infty$ otherwise. Each finite
endpoint is at distance $k\Delta/2$ from $j\Delta$, and so
$v_j=1-N_jQ(k\Delta/(2\sigma))$, where $N_j\in\{0,1,2\}$ is the number of
finite endpoints of $\mathcal{I}_j$. Exactly $M-k$ indices satisfy $j\ge k$,
and exactly $M-k$ satisfy $j\le M-1-k$, so that $\sum_jN_j=2(M-k)$, which
gives (\ref{eq:Gexact}). The last assertion follows since $(M-k)/(M-1)$ is
non-decreasing in $M$ and tends to $1$.
\end{proof}

\begin{corollary}
\label{cor:zzgauss}
In the setting of Proposition~\ref{prop:gauss} with $d=1$, for every
$k$-list estimator, including randomized ones, $\sup_\theta\E_\theta\{\epsilon^2\}
\ge\sigma^2/k^2$.
\end{corollary}

\begin{proof}
Let $A>0$ and consider the uniform prior on $[0,A]$. For given $\Delta$ and $M$,
and for $a\in[0,A-(M-1)\Delta]$, all the numbers $p(a+j\Delta)$ are equal to
$1/A$, and by translation invariance, the inner integral in (\ref{eq:zzprob})
equals $G_{M,k}(\Delta;\sigma)/A$. Since $S_{M,k}\ge0$, the right-hand side of
(\ref{eq:zzprob}) is at least $[1-(M-1)\Delta/A]^+G_{M,k}(\Delta;\sigma)/(M-1)$.
Denote by $\Phi_A(\Delta)$ the expression in the square brackets of (\ref{eq:zz})
under the uniform prior on $[0,A]$. Then, for every $\Delta>0$ and every
$M\ge k+1$, $\liminf_{A\to\infty}\Phi_A(\Delta)\ge G_{M,k}(\Delta;\sigma)/(M-1)$,
and therefore, by Lemma~\ref{lem:largeM},
$\liminf_{A\to\infty}\Phi_A(\Delta)\ge2Q(k\Delta/(2\sigma))$. Since the maximum risk
is at least the Bayes risk for every $A$, (\ref{eq:zz}) and Fatou's lemma give
\begin{equation}
\sup_\theta\E_\theta\{\epsilon^2\}\ge\liminf_{A\to\infty}\int_0^\infty
\frac{\Delta}{2}\Phi_A(\Delta)\dd\Delta\ge\int_0^\infty\Delta Q\left(\frac{k\Delta}
{2\sigma}\right)\dd\Delta=\frac{4\sigma^2}{k^2}\int_0^\infty uQ(u)\dd u=
\frac{\sigma^2}{k^2},
\end{equation}
where we used $\int_0^\infty uQ(u)\dd u=\frac{1}{2}\int_0^\infty u^2
\frac{\mathrm{e}^{-u^2/2}}{\sqrt{2\pi}}\dd u=\frac{1}{4}$. For a randomized
list, whose randomization is independent of $Y$ and has a distribution that
does not depend on $\theta$, the Bayes risk is an average, over the
randomization, of Bayes risks of deterministic lists, so that the same bound
applies.
\end{proof}

\begin{remark}[Few hypotheses do not suffice]
\label{rem:kplus1}
With $M=k+1$, the bound for the Gaussian model is only $\sigma^2/k^3$. Indeed,
$\Sk$ of $k+1$ numbers is their minimum, and so, for the uniform prior on
$[0,A]$, the integrand in (\ref{eq:zzprob}) vanishes unless all the $k+1$
points $a+j\Delta$ lie in $[0,A]$; hence, by Lemma~\ref{lem:largeM}, the
right-hand side of (\ref{eq:zzprob}) equals exactly $[1-k\Delta/A]^+
G_{k+1,k}(\Delta;\sigma)/k=[1-k\Delta/A]^+2Q(k\Delta/(2\sigma))/k$, and, by
monotone convergence as $A\to\infty$, (\ref{eq:zz}) with $M=k+1$ gives
exactly $(1/k)\cdot\sigma^2/k^2$. Many hypotheses are thus essential for the correct
decay rate.
\end{remark}

\subsection{Vector Parameters}
\label{subsec:zzvec}

Throughout this subsection, $d\ge1$ is arbitrary. The approach of
\cite{BSEV97} reduces the vector problem to a scalar one along a fixed unit
vector $\mathbf{e}$: it lower bounds $\E\{\langle \mathbf{e},\hat{\theta}-\theta\rangle^2\}$ by means
of tests between hypotheses that differ by a shift, with decision rules that
depend on the estimate only through its projection $\langle \mathbf{e},\hat{\theta}\rangle$,
so that the decision regions are bounded by hyperplanes orthogonal to $\mathbf{e}$. A
list version of this approach, with $M$ hypotheses equally spaced along $\mathbf{e}$,
would use as cells the slabs between consecutive parallel hyperplanes
orthogonal to $\mathbf{e}$. Since $|\langle \mathbf{e},\hat{\theta}_i-\theta\rangle|\le
\|\hat{\theta}_i-\theta\|$, this yields a valid bound, but only for the scalar
problem of estimating $\langle \mathbf{e},\theta\rangle$, and the resulting bound decays
like $k^{-2}$, whereas the correct rate is $k^{-2/d}$
(Proposition~\ref{prop:gauss}). To capture the correct rate, the cells must be
bounded in all directions, and we therefore place the hypotheses on a lattice:
the equally spaced points, the intervals around them and the half spacing
$\Delta/2$ of
Theorem~\ref{thm:zz} are replaced by the lattice points, their cells and the
packing radius, and the key property remains that $k$ candidates lie in at
most $k$ cells.

\paragraph{Lattice preliminaries.}
A lattice $\mathcal{L}\subset\reals^d$ (of full rank) is the set of all
integer linear combinations of $d$ linearly independent vectors
\cite{CS99}; for example, $\mathbb{Z}^d$, or the hexagonal lattice in
$\reals^2$, generated by $(1,0)$ and $(1/2,\sqrt{3}/2)$. The \emph{Voronoi cell}
of a lattice point $\lambda$ is the set of points of $\reals^d$ that are at
least as close to $\lambda$ as to any other lattice point. All Voronoi cells
are translates of the Voronoi cell of the origin. Since neighboring cells
share boundary points, we fix a Borel set $\mathcal{V}$, obtained from the
Voronoi cell of the origin by removing part of its boundary, such that the
translates $\lambda+\mathcal{V}$, $\lambda\in\mathcal{L}$, are pairwise disjoint
and cover $\reals^d$ (for $\mathbb{Z}$, $\mathcal{V}=[-1/2,1/2)$). The
\emph{packing radius} $\eta$ of $\mathcal{L}$ is half the minimum distance
between two distinct lattice points, and the \emph{covering radius}
$\bar{\eta}$ is the largest distance between a point of the Voronoi cell of
the origin and the origin. The property that we need is the following:
\begin{equation}
\label{eq:packing}
\text{every point outside }\lambda+\mathcal{V}\text{ is at distance at least }
\eta\text{ from }\lambda.
\end{equation}
Indeed, if $\|z-\lambda\|<\eta$, then, for every other lattice point
$\lambda'$, $\|z-\lambda'\|\ge\|\lambda'-\lambda\|-\|z-\lambda\|>2\eta-\eta>
\|z-\lambda\|$, so $z$ lies in the interior of the Voronoi cell of $\lambda$,
which belongs to $\lambda+\mathcal{V}$ and to no other translate. Finally, the
\emph{packing density} $\kappa_{\mathcal{L}}=\omega_d\eta^d/\mathrm{vol}(
\mathcal{V})\le1$ is the fraction of space covered by the disjoint balls of
radius $\eta$ around the lattice points. For $\mathbb{Z}$: $\eta=1/2$ and
$\kappa=1$; for $\mathbb{Z}^2$: $\eta=1/2$ and $\kappa=\pi/4\approx0.785$; for the
hexagonal lattice: $\eta=1/2$ and $\kappa=\pi/\sqrt{12}\approx0.907$, which is
the largest packing density in $\reals^2$ \cite{CS99}. Scaling by $\Delta>0$,
the lattice $\Delta\mathcal{L}$ has the cells $\Delta\lambda+\Delta\mathcal{V}$
and the packing radius $\Delta\eta$.

\paragraph{The bound.}
For a finite set $\mathcal{T}\subset\mathcal{L}$ with $|\mathcal{T}|\ge k+1$
elements, an anchor $a\in\reals^d$, $\Delta>0$ and $y\in\mathcal{Y}$, let
\begin{equation}
S_{\mathcal{T},k}(y;a,\Delta)=\Sk\left\{p(a+\Delta\lambda)f(y|a+\Delta\lambda):~
\lambda\in\mathcal{T}\right\},
\end{equation}
where, as before, points $a+\Delta\lambda\notin\Theta$ contribute zero.

\begin{theorem}
\label{thm:zzvec}
For every $k$-list estimator, every $\Delta>0$ and every finite
$\mathcal{T}\subset\mathcal{L}$ with $|\mathcal{T}|\ge k+1$,
\begin{equation}
\label{eq:zzvecprob}
\Prob\{\epsilon\ge\Delta\eta\}\ge\frac{1}{|\mathcal{T}|}\int_{\reals^d}\dd a
\int_{\mathcal{Y}}\dd\mu(y)\,S_{\mathcal{T},k}(y;a,\Delta),
\end{equation}
and consequently,
\begin{equation}
\label{eq:zzvec}
\E\{\epsilon^2\}\ge\int_0^\infty2\eta^2\Delta\sup_{\mathcal{T}}\left[
\frac{1}{|\mathcal{T}|}\int_{\reals^d}\dd a\int_{\mathcal{Y}}\dd\mu(y)\,
S_{\mathcal{T},k}(y;a,\Delta)\right]\dd\Delta.
\end{equation}
\end{theorem}

\begin{proof}
Fix $\Delta>0$ and $\mathcal{T}$, let $M=|\mathcal{T}|$, and follow the proof of
Theorem~\ref{thm:zz}, with the hypotheses $\theta_\lambda=a+\Delta\lambda$,
$\lambda\in\mathcal{T}$, prior weights proportional to $p(\theta_\lambda)$, and
an anchor $a\in\reals^d$. Step~1 is unchanged. In Step~2, the rule outputs
those $\lambda$ for which the cell $\theta_\lambda+\Delta\mathcal{V}$ contains a
candidate; these cells are disjoint, so at most $k$ hypotheses are output. In
Step~3, if the rule misses $\theta_\lambda$, no candidate lies in
$\theta_\lambda+\Delta\mathcal{V}$, and by (\ref{eq:packing}), applied to
$\Delta\mathcal{L}$, $\epsilon\ge\Delta\eta$; this condition involves $a$ only
through $\theta_\lambda$. In Step~4, integrating over $a\in\reals^d$ and
substituting $\theta=a+\Delta\lambda$, each of the $M$ terms becomes the
probability that no candidate lies in $\theta+\Delta\mathcal{V}$, which is at
most $\Prob\{\epsilon\ge\Delta\eta\}$. This gives (\ref{eq:zzvecprob}), and
(\ref{eq:zzvec}) follows from $\E\{\epsilon^2\}=\int_0^\infty2t\Prob\{\epsilon\ge
t\}\dd t$ with $t=\Delta\eta$.
\end{proof}

\begin{figure}[t]
\centering
\includegraphics[width=0.62\textwidth]{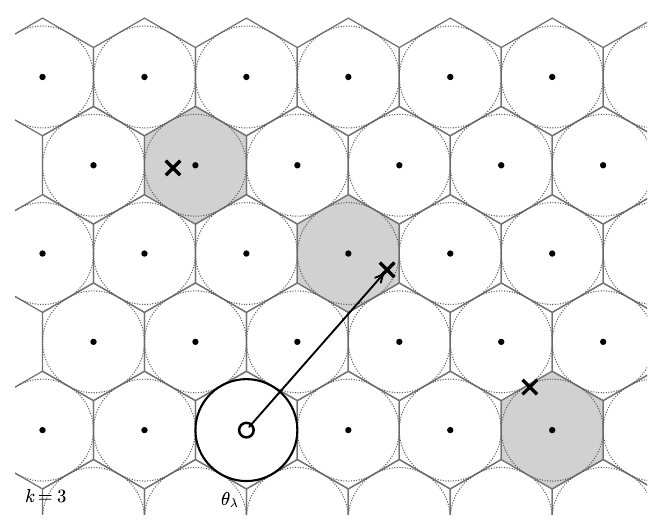}
\caption{The decision rule in the proof of Theorem~\ref{thm:zzvec}, for the
hexagonal lattice, $\Delta=1$ and $k=3$. Dots: the hypotheses
$a+\Delta\lambda$; hexagons: their cells $a+\Delta\lambda+\Delta\mathcal{V}$;
dotted circles: the discs of radius $\Delta\eta$ inscribed in the cells.
Crosses: the three candidates. The rule outputs the hypotheses whose cells
(shaded) contain a candidate. If the true parameter is a hypothesis
$\theta_\lambda$ whose cell is not shaded (open circle), then no candidate lies
in its cell, hence none lies in the disc of radius $\Delta\eta$ around it (solid
circle), and so $\epsilon\ge\Delta\eta$, by (\ref{eq:packing}); the arrow points to the
nearest candidate.}
\label{fig:latrule}
\end{figure}

For $d=1$ and $\mathcal{L}=\mathbb{Z}$, we have $\eta=1/2$ and
$2\eta^2\Delta=\Delta/2$, and (\ref{eq:zzvecprob}) coincides with
(\ref{eq:zzprob}), except that $1/(M-1)$ is replaced by $1/M$ (the half-line
cells have no natural counterpart for $d\ge2$); the difference is immaterial
for large $M$. We refer to Theorem~\ref{thm:zz} as the scalar
list CZZ bound and to Theorem~\ref{thm:zzvec} as the lattice list CZZ bound.
Figure~\ref{fig:latrule} illustrates the construction in the proof for the
hexagonal lattice.

\paragraph{The Gaussian location model.}
We now evaluate Theorem~\ref{thm:zzvec} in the setting of
Proposition~\ref{prop:gauss}, i.e., $Y=\theta+\sigma Z$ with
$Z\sim\mathcal{N}(0,I_d)$, so that $f(y|\theta)=\phi_\sigma(y-\theta)$, with
$\phi_\sigma$ the $\mathcal{N}(0,\sigma^2I_d)$ density of (\ref{eq:phisigma}).
The plan is as follows. With a flat prior and a very
large set $\mathcal{T}$, the optimal decision rule of Step~1 outputs the $k$
hypotheses nearest to $y$, and it misses the true hypothesis $\theta_\lambda$ if
and only if $\theta_\lambda$ is not among the $k$ hypotheses nearest to
$y=\theta_\lambda+\sigma Z$. By the translation invariance of the lattice, this
event depends only on the noise $\sigma Z$: it is the event that the origin is
not among the $k$ points of $\Delta\mathcal{L}$ nearest to $\sigma Z$.
Accordingly, for $\Delta>0$, define
\begin{equation}
\mathcal{W}(\Delta)=\{z\in\reals^d:~\text{the origin is among the }k\text{ points
of }\Delta\mathcal{L}\text{ nearest to }z\}
\end{equation}
(ties occur only on a set of measure zero). The expression in the square
brackets of (\ref{eq:zzvec}) then tends to $\Prob\{\sigma
Z\notin\mathcal{W}(\Delta)\}$ (Lemma~\ref{lem:W} below). For $d=1$ and
$\mathcal{L}=\mathbb{Z}$, $\mathcal{W}(\Delta)=(-k\Delta/2,k\Delta/2)$, and this
is Lemma~\ref{lem:largeM}. In general, $\mathcal{W}(\Delta)$ is not a ball, but
its volume is known exactly, and replacing it by the ball of the same volume
yields a closed-form bound (Corollary~\ref{cor:zzvecgauss}). Let
\begin{equation}
\label{eq:bk}
b_k=\left(\frac{k\,\mathrm{vol}(\mathcal{V})}{\omega_d}\right)^{1/d},\qquad
B_k=\bar{\eta}+b_k,
\end{equation}
so that the ball of radius $b_k$ has the volume of $k$ Voronoi cells.

\begin{lemma}
\label{lem:W}
For every $\Delta>0$:
\begin{enumerate}
\item[(a)] $\mathcal{W}(\Delta)$ is contained in the ball of radius $\Delta B_k$
around the origin, and $\mathrm{vol}(\mathcal{W}(\Delta))=k\Delta^d
\mathrm{vol}(\mathcal{V})$.
\item[(b)] Let $\mathcal{T}_R=\{\lambda\in\mathcal{L}:\|\lambda\|\le R\}$. Then
\begin{equation}
\label{eq:Wlimit}
\lim_{R\to\infty}\frac{1}{|\mathcal{T}_R|}\int_{\reals^d}\Sk\left\{\phi_\sigma
(y-\Delta\lambda):~\lambda\in\mathcal{T}_R\right\}\dd y=\Prob\{\sigma Z\notin
\mathcal{W}(\Delta)\}.
\end{equation}
\end{enumerate}
\end{lemma}

\begin{proof}
(a) By scaling, it suffices to consider $\Delta=1$. We use the following
counting estimate: for every $x\in\reals^d$ and $r>\bar{\eta}$, the open ball
$\mathcal{B}(x,r)$ of radius $r$ around $x$ contains at least
$\omega_d(r-\bar{\eta})^d/\mathrm{vol}(\mathcal{V})$ lattice points. Indeed,
every point $z$ of the ball $\mathcal{B}(x,r-\bar{\eta})$ belongs to $\lambda+\mathcal{V}$
for some $\lambda\in\mathcal{L}$, and then $\|z-\lambda\|\le\bar{\eta}$, so that
$\|\lambda-x\|<r$; hence $\mathcal{B}(x,r-\bar{\eta})$ is covered by the cells of the
lattice points in $\mathcal{B}(x,r)$, and the estimate follows by comparing volumes. Now,
if $\|z\|>B_k$, apply the estimate with $x=z$ and $r=\|z\|$: the open ball
$\mathcal{B}(z,\|z\|)$ contains more than $\omega_db_k^d/\mathrm{vol}(\mathcal{V})=k$
lattice points, all of them strictly closer to $z$ than the origin, which lies
on the boundary of this ball. Thus, the origin is not among the $k$ lattice
points nearest to $z$, i.e., $z\notin\mathcal{W}(1)$. For the volume, note that
every point $z$ has exactly $k$ nearest lattice points (up to ties, which occur
on a set of measure zero), and $\lambda$ is one of them if and only if
$z-\lambda\in\mathcal{W}(1)$. Thus,
$\sum_{\lambda\in\mathcal{L}}1\{z-\lambda\in\mathcal{W}(1)\}=k$ for almost every
$z$. Integrating this identity over $z\in\mathcal{V}$, and noting that the sets
$\mathcal{V}-\lambda$, $\lambda\in\mathcal{L}$, partition $\reals^d$, gives
$\mathrm{vol}(\mathcal{W}(1))=k\,\mathrm{vol}(\mathcal{V})$.

(b) The proof, which consists of showing that hypotheses near the boundary of
$\mathcal{T}_R$ have a negligible effect, is given in Appendix~\ref{app:W}.
\end{proof}

Figure~\ref{fig:W} shows the set $\mathcal{W}(1)$ for the hexagonal lattice
and $k=1,2,3$, together with the disc of the same area, which replaces
$\mathcal{W}(\Delta)$ in Step~(iii) of the proof of
Corollary~\ref{cor:zzvecgauss} below. For $k=1$, $\mathcal{W}(1)$ is the Voronoi
cell of the origin; for $k\ge2$, it need not be convex, as the case $k=2$
shows.

\begin{figure}[t]
\centering
\includegraphics[width=\textwidth]{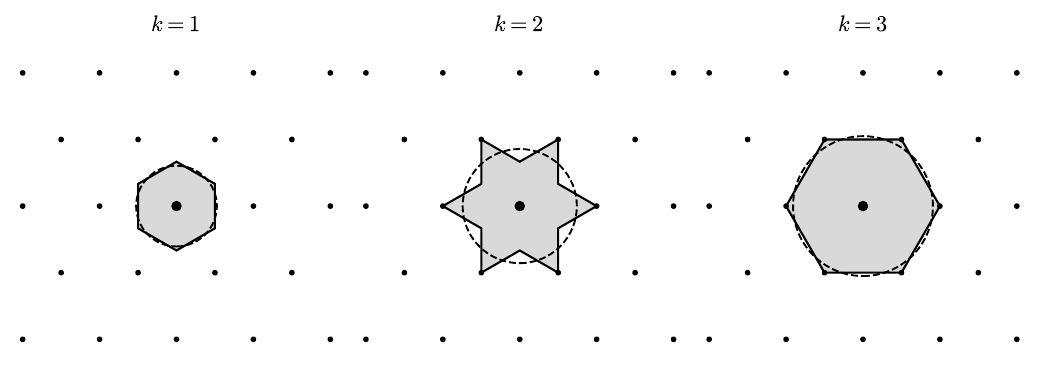}
\caption{The set $\mathcal{W}(1)$ of points whose $k$ nearest lattice points
include the origin (shaded), for the hexagonal lattice with unit minimum
distance and $k=1,2,3$, computed exactly from this definition. Dots: lattice
points. Dashed: the disc of the same
area, $k\,\mathrm{vol}(\mathcal{V})$, i.e., of radius $b_k$ (\ref{eq:bk}), which
replaces $\mathcal{W}(1)$ in Step~(iii) of the proof of
Corollary~\ref{cor:zzvecgauss}.}
\label{fig:W}
\end{figure}

\begin{corollary}
\label{cor:zzvecgauss}
In the setting of Proposition~\ref{prop:gauss}, for every lattice
$\mathcal{L}$ and every $k$-list estimator,
\begin{equation}
\label{eq:zzvecgauss}
\sup_\theta\E_\theta\{\epsilon^2\}\ge d\sigma^2\kappa_{\mathcal{L}}^{2/d}
k^{-2/d}.
\end{equation}
\end{corollary}

\begin{proof}
We proceed in four steps.

\emph{(i) A flat prior.} Let $p$ be the uniform density on a cube of side
$A$. For every anchor $a$ such that all the hypotheses $a+\Delta\lambda$,
$\lambda\in\mathcal{T}_R$, lie in the cube, the numbers
$p(a+\Delta\lambda)f(y|a+\Delta\lambda)$ are $A^{-d}\phi_\sigma(y-a-\Delta\lambda)$,
and so, by translation invariance, $\int S_{\mathcal{T}_R,k}(y;a,\Delta)\dd y$
equals $A^{-d}$ times the integral on the left-hand side of (\ref{eq:Wlimit}).
These anchors form a set of volume at least $(A-2\Delta R)^d$. Hence, for
$A>2\Delta R$, the expression in the square brackets of (\ref{eq:zzvec}), with
$\mathcal{T}=\mathcal{T}_R$, is at least $(1-2\Delta R/A)^d$ times the expression
under the limit in (\ref{eq:Wlimit}).

\emph{(ii) Many hypotheses.} Letting first $A\to\infty$ and then $R\to\infty$,
and using Lemma~\ref{lem:W}(b), the $\liminf$ as $A\to\infty$ of the expression
in the square brackets of (\ref{eq:zzvec}) is at least $\Prob\{\sigma Z\notin
\mathcal{W}(\Delta)\}$ for every $\Delta>0$. Since the maximum risk is at least
the Bayes risk for every $A$, Fatou's lemma gives
\begin{equation}
\label{eq:zzvecexact}
\sup_\theta\E_\theta\{\epsilon^2\}\ge\int_0^\infty2\eta^2\Delta\Prob\{\sigma
Z\notin\mathcal{W}(\Delta)\}\dd\Delta.
\end{equation}

\emph{(iii) Replacing $\mathcal{W}(\Delta)$ by a ball.} Since $\phi_\sigma$ is a
decreasing function of $\|z\|$, among all Borel sets of a given volume, the
ball centered at the origin has the largest probability under
$\mathcal{N}(0,\sigma^2I_d)$. By Lemma~\ref{lem:W}(a), the ball with the same
volume as $\mathcal{W}(\Delta)$ has radius $b_k\Delta$. Therefore,
$\Prob\{\sigma Z\notin\mathcal{W}(\Delta)\}\ge\Prob\{\sigma\|Z\|>b_k\Delta\}$.

\emph{(iv) Integration.} Substituting $u=b_k\Delta/\sigma$,
\begin{equation}
\int_0^\infty2\eta^2\Delta\Prob\{\sigma\|Z\|>b_k\Delta\}\dd\Delta=
\frac{\eta^2\sigma^2}{b_k^2}\int_0^\infty2u\Prob\{\|Z\|>u\}\dd u=
\frac{\eta^2\sigma^2}{b_k^2}\E\{\|Z\|^2\}=\frac{d\sigma^2\eta^2}{b_k^2},
\end{equation}
and $\eta^2/b_k^2=(\omega_d\eta^d/(k\,\mathrm{vol}(\mathcal{V})))^{2/d}=
\kappa_{\mathcal{L}}^{2/d}k^{-2/d}$.
\end{proof}

For $d=1$, $\kappa_{\mathbb{Z}}=1$, and (\ref{eq:zzvecgauss}) recovers
Corollary~\ref{cor:zzgauss}. For $d\ge2$, the packing density of every
lattice is smaller than $1$, and so, in the Gaussian location model,
(\ref{eq:zzvecgauss}) is weaker than the entropy-power bound
$d\sigma^2k^{-2/d}$ by the factor $\kappa_{\mathcal{L}}^{2/d}$. This loss
reflects the fact that the cells of a lattice are not balls. The best choice
is a lattice of maximum packing density, e.g., the hexagonal lattice for
$d=2$. Step~(iii) of the proof also loses something, and the right-hand side of
(\ref{eq:zzvecexact}) can be computed exactly. For $z\ne0$, the origin is
among the $k$ points of $\Delta\mathcal{L}$ nearest to $z$ if and only if at
most $k-1$ points $\Delta\lambda$, $\lambda\in\mathcal{L}\setminus\{0\}$, are
strictly closer to $z$, i.e., satisfy $\Delta<T_\lambda(z)$, where
$T_\lambda(z)=2\langle z,\lambda\rangle/\|\lambda\|^2$. Thus, up to ties,
$z\notin\mathcal{W}(\Delta)$ if and only if $\Delta<T_k(z)$, the $k$-th
largest of the numbers $T_\lambda(z)$. Since $T_k$ is positively
homogeneous of degree $1$,
\begin{equation}
\label{eq:zzvecexact2}
\int_0^\infty2\eta^2\Delta\Prob\{\sigma Z\notin\mathcal{W}(\Delta)\}\dd\Delta=
\eta^2\E\left\{T_k(\sigma Z)^2\right\}=d\eta^2\sigma^2\E\left\{
T_k(\Omega)^2\right\},
\end{equation}
where $\Omega$ is uniformly distributed on the unit sphere. For $d=2$ and the
hexagonal lattice ($\eta=1/2$, nearest neighbors at the angles $m\pi/3$),
consider directions $\Omega=(\cos\varphi,\sin\varphi)$ with
$0\le\varphi\le\pi/6$, which suffices by symmetry. The six nearest neighbors
give the values $2\cos(\varphi-m\pi/3)$, the largest two being $2\cos\varphi$
and $2\cos(\pi/3-\varphi)$; the next shell ($\|\lambda\|=\sqrt{3}$) gives at
most $(2/\sqrt{3})\cos(\pi/6-\varphi)\le2\cos(\pi/3-\varphi)$, and all other
lattice points give at most $2/\|\lambda\|\le1\le2\cos(\pi/3-\varphi)$. Hence,
for $k=1$ and $k=2$, (\ref{eq:zzvecexact2}) equals
$\frac{6}{\pi}\int_0^{\pi/6}2\cos^2\varphi\,\dd\varphi=1+\frac{3\sqrt{3}}{2\pi}
\approx1.8270$ and $\frac{6}{\pi}\int_0^{\pi/6}2\cos^2(\pi/3-\varphi)\dd\varphi=1$,
respectively (with $\sigma=1$). Thus, for $k=2$, the exact lattice list CZZ
bound coincides with the entropy-power value $2/k=1$. For $k=3$ and $k=4$,
numerical integration of (\ref{eq:zzvecexact2}) gives $0.6090$ and $0.4567$.
Table~\ref{tab:vec}
summarizes the values for $d=2$ and $\sigma=1$. As in the scalar case, the
list CZZ bounds are expected to be more useful in the presence of ambiguity than
in the Gaussian location model (see Section~\ref{sec:numerical}).

\begin{table}[t]
\centering
\begin{tabular}{|c|c|c|c|c|c|c|}
\hline
list & minimax & entropy- & \multicolumn{2}{c|}{lattice list CZZ, hexagonal}
& \multicolumn{2}{c|}{lattice list CZZ, square}\\
size $k$ & value $D_{k,2}$ & power $2/k$ & Cor.~\ref{cor:zzvecgauss} &
(\ref{eq:zzvecexact2}) & Cor.~\ref{cor:zzvecgauss} &
(\ref{eq:zzvecexact2})\\
\hline
1 & 2 & 2.0000 & 1.8138 & 1.8270 & 1.5708 & 1.6366\\
2 & 1.3634 & 1.0000 & 0.9069 & 1.0000 & 0.7854 & 0.8183\\
3 & $\le0.9257$ & 0.6667 & 0.6046 & 0.6090 & 0.5236 & 0.5572\\
4 & $\le0.7268$ & 0.5000 & 0.4534 & 0.4567 & 0.3927 & 0.3943\\
\hline
\end{tabular}
\caption{The two-dimensional Gaussian location model ($\sigma=1$): the minimax
$k$-list mean squared error $D_{k,2}$, the entropy-power bound $2/k$
(Section~\ref{sec:entropy}), and the lattice list CZZ bound, both in the
closed form $2\kappa_{\mathcal{L}}/k$ of Corollary~\ref{cor:zzvecgauss}, with
$\kappa_{\mathcal{L}}=\pi/\sqrt{12}$ for the hexagonal lattice and
$\kappa_{\mathcal{L}}=\pi/4$ for the square lattice, and in the exact form
(\ref{eq:zzvecexact2}) (closed form for the hexagonal lattice with $k=1,2$;
numerical integration otherwise). For $k=3,4$, the upper
bounds on $D_{k,2}$ are the values $2-27/(8\pi)$ and $2-4/\pi$ of the best
configurations that we know of (a regular triangle and a square).}
\label{tab:vec}
\end{table}

\section{List Versions of Test-Point Minimax Bounds}
\label{sec:testpoints}

The bounds of Sections~\ref{sec:entropy} and~\ref{sec:zz} are Bayesian: they
require a prior density, they are tailored to the squared error, and
Corollary~\ref{cor:vt} also requires regularity conditions. Minimax lower
bounds were obtained from them by choosing a prior. In this section, we take
a more direct route, which is a classical technique in minimax theory
\cite{Tsy09}: the maximum risk is lower bounded by the average risk over a
\emph{finite} set of test points in the parameter space, and the latter is
related to a hypothesis testing problem among these points. Fano's inequality
is a common tool for bounding the error probability in this testing problem
(see \cite{SC21} for a survey), and \cite{DW13} gives versions of it that bound
directly the probability that an estimator is within a given distance of the
parameter, as well as a continuum, volume-based version. The bounds of this
section hold for general loss functions, involve no prior density, no
integration over the position of the test points and no regularity
conditions, and they are expressed in terms of the same operation $\Sk$ as in
Section~\ref{sec:zz}. The price is that, in the Gaussian location model, they
give smaller constants than the bounds of Sections~\ref{sec:entropy}
and~\ref{sec:zz} (Table~\ref{tab:summary}). For $k=1$, bounds of this type
were studied in \cite{Merhav24}, and the results below extend some of them to
lists; the presentation is self-contained.

We build on \cite{Merhav24} for two reasons. First, its bounds are designed to be simple to compute, with few
auxiliary parameters and essentially no regularity conditions, in contrast to
Fano- and Assouad-type bounds with many hypotheses \cite{Tsy09}; they are also local, which
makes them comparable with the exact local values of the Gaussian location
model (Remark~\ref{rem:localgauss}). Second, their proofs bound the average
risk over the test points separately for every observation, and this is the
step that extends directly to lists: Proposition~\ref{prop:convex} is the list
version of the two-point bound \cite[Theorem~1]{Merhav24}, since two of the
$k+1$ test points must share the same nearest candidate, and Remark~\ref{rem:exactbayes} is the list version of the pointwise
minimization of \cite[Section~4.1]{Merhav24}, via $k$-point quantization.

The list CZZ bounds of Section~\ref{sec:zz} and the bounds of this section
share the same basic step: the list estimator is converted into a decision
rule that outputs $k$ of $M$ hypotheses, and the result is expressed through
the minimum probability of list error, i.e., through $\Sk$. The two
reductions differ, however, in three respects. First, in the list CZZ bounds,
the hypotheses are weighted by the prior density, and the bound is integrated
over the position $a$ of the hypotheses; this integration is what turns tests
among finitely many points into a bound on the Bayesian risk. Here, the test
points are fixed, their weights $\alpha$ are free, and a single test bounds
the maximum risk. Second, the list CZZ bounds use a test for every spacing
$\Delta$ and combine all of them through the identity (\ref{eq:tail}), which
is specific to the squared error and takes into account the whole
distribution of $\epsilon$. Here, a single spacing is used, and the loss
enters only through $\rho_\Delta$, its smallest value at distance at least
$\Delta/2$ from the origin, as in Markov's inequality. This is the source of
both the generality of the bounds of this section and their smaller
constants. Third, the decision rules are induced differently.
In Section~\ref{sec:zz}, the list is mapped into a decision rule through a
partition of the parameter space into cells, which is constructed such that
every error of the rule forces $\epsilon\ge\Delta/2$; for $d\ge2$, this
requires the lattice construction. Here, no partition is needed: the
separation of the test points directly guarantees that at most $k$ of them are
within distance $\Delta/2$ of some candidate. Proposition~\ref{prop:convex}
below departs further from the CZZ approach: it uses only $k+1$ test points,
two of which must share the same nearest candidate, and the convexity and
symmetry of the loss then bound the sum of their two losses.

In this section, $\theta$ is a deterministic unknown parameter in a set
$\Theta\subseteq\reals^d$, and we consider a loss function
$\rho:\reals^d\to[0,\infty)$ with $\rho(0)=0$, evaluated at the difference
between a candidate and the parameter. The risk of a $k$-list estimator at
$\theta$ is $\E_\theta\{\min_{1\le i\le k}\rho(\hat{\theta}_i(Y)-\theta)\}$,
and we lower bound its maximum over $\Theta$. For $\rho(x)=\|x\|^2$, this is
the minimax version of the problem of Section~\ref{sec:setup}. For $\Delta>0$,
let
\begin{equation}
\label{eq:rhoDelta}
\rho_\Delta=\inf\{\rho(x):~\|x\|\ge\Delta/2\}.
\end{equation}
For a loss of the form $\rho(x)=\bar{\rho}(\|x\|)$ with $\bar{\rho}$
non-decreasing, $\rho_\Delta=\bar{\rho}(\Delta/2)$, and for $d=1$ and a loss
that is non-increasing on $(-\infty,0]$ and non-decreasing on $[0,\infty)$,
$\rho_\Delta=\min\{\rho(\Delta/2),\rho(-\Delta/2)\}$.

Let $\theta_0,\ldots,\theta_{M-1}\in\Theta$ be $M$ test
points, and let $\alpha=(\alpha_0,\ldots,\alpha_{M-1})$ be a probability vector
of prior weights on them. The relevant hypothesis testing quantity is the
minimum probability of list error with list size $k<M$,
\begin{equation}
\label{eq:listerror}
P_k(\alpha;\theta_0,\ldots,\theta_{M-1})=\int_{\mathcal{Y}}\Sk\left\{\alpha_j
f(y|\theta_j):~0\le j\le M-1\right\}\dd\mu(y),
\end{equation}
which, as in Step~1 of the proof of Theorem~\ref{thm:zz}, is the smallest
probability that a decision rule that outputs $k$ of the $M$ hypotheses misses
the true one, when the true hypothesis is drawn according to $\alpha$.

\begin{proposition}
\label{prop:pigeon}
Let $M\ge k+1$, and let $\theta_0,\ldots,\theta_{M-1}\in\Theta$ satisfy
$\|\theta_j-\theta_l\|\ge\Delta$ for all $j\ne l$, where $\Delta>0$. Then, for
every $k$-list estimator and every probability vector $\alpha$,
\begin{equation}
\label{eq:pigeon}
\sup_{\theta\in\Theta}\E_\theta\left\{\min_{1\le i\le k}\rho(\hat{\theta}_i(Y)
-\theta)\right\}\ge\rho_\Delta\cdot P_k(\alpha;\theta_0,\ldots,\theta_{M-1}).
\end{equation}
\end{proposition}

\begin{proof}
The maximum risk is at least the average risk with respect to $\alpha$:
\begin{equation}
\label{eq:avgrisk}
\sup_{\theta\in\Theta}\E_\theta\left\{\min_i\rho(\hat{\theta}_i(Y)-\theta)
\right\}\ge\int_{\mathcal{Y}}\sum_{j=0}^{M-1}\alpha_jf(y|\theta_j)\min_i
\rho(\hat{\theta}_i(y)-\theta_j)\dd\mu(y).
\end{equation}
Fix $y$, and say that the test point $\theta_j$ is \emph{covered} if
$\|\hat{\theta}_i(y)-\theta_j\|<\Delta/2$ for some $i$. A single candidate
cannot cover two test points, since otherwise, by the triangle inequality,
these two test points would be at distance less than $\Delta$ from each other.
Hence, at most $k$ test points are covered, and the set $\mathcal{U}(y)$ of
uncovered test points contains at least $M-k$ indices. For
$j\in\mathcal{U}(y)$, every candidate satisfies
$\|\hat{\theta}_i(y)-\theta_j\|\ge\Delta/2$, and so
$\rho(\hat{\theta}_i(y)-\theta_j)\ge\rho_\Delta$. Therefore, the integrand on
the right-hand side of (\ref{eq:avgrisk}) is at least
\begin{equation}
\rho_\Delta\sum_{j\in\mathcal{U}(y)}\alpha_jf(y|\theta_j)\ge\rho_\Delta\cdot
\Sk\left\{\alpha_jf(y|\theta_j):~0\le j\le M-1\right\},
\end{equation}
and integration over $y$ yields (\ref{eq:pigeon}).
\end{proof}

When $P_k(\alpha;\theta_0,\ldots,\theta_{M-1})$ is hard to compute, any lower
bound on it may be substituted in (\ref{eq:pigeon}). For example, let $j^\circ$
be the index of the true hypothesis, drawn according to $\alpha$, and let $Y$
be the observation. Fano's inequality for list decoding \cite[Appendix~3.E]{RS14}
implies that every decision rule that outputs $k$ of the $M$ hypotheses, and
misses the true one with probability $P$, satisfies $H(j^\circ|Y)\le
h_{\rm b}(P)+(1-P)\ln k+P\ln M$, where $h_{\rm b}$ is the binary entropy
function in nats. Since $h_{\rm b}(P)\le\ln2$, it follows that
\begin{equation}
P_k(\alpha;\theta_0,\ldots,\theta_{M-1})\ge\frac{H(j^\circ|Y)-\ln k-\ln2}{\ln(M/k)}.
\end{equation}
Refinements based on $f$-divergences are given in \cite{Sason19}, and further
Fano-type lower bounds on the minimum probability of list error in
\cite{Dulek23}.

\begin{proposition}
\label{prop:convex}
Assume, in addition, that $\rho$ is convex and symmetric, i.e.,
$\rho(-x)=\rho(x)$. Let $\theta_0,\ldots,\theta_k\in\Theta$ be $k+1$ test points
satisfying $\|\theta_j-\theta_l\|\ge\Delta$ for all $j\ne l$, and let
$\alpha=(\alpha_0,\ldots,\alpha_k)$ be a probability vector. Then, for every
$k$-list estimator,
\begin{equation}
\label{eq:convex}
\sup_{\theta\in\Theta}\E_\theta\left\{\min_{1\le i\le k}\rho(\hat{\theta}_i(Y)
-\theta)\right\}\ge2\rho_\Delta\int_{\mathcal{Y}}
\min_{0\le j\le k}\alpha_jf(y|\theta_j)\dd\mu(y).
\end{equation}
\end{proposition}

\begin{proof}
We start again from (\ref{eq:avgrisk}), now with $M=k+1$. Fix $y$, and assign
to every test point $\theta_j$ an index
$i(j)\in\arg\min_i\rho(\hat{\theta}_i(y)-\theta_j)$. Since there are $k+1$ test
points and only $k$ candidates, there exist $j_1\ne j_2$ with
$i(j_1)=i(j_2)$; denote this common index by $i$ and let
$\vartheta=\hat{\theta}_i(y)$. Then, writing $\underline{w}(y)=\min_j\alpha_j
f(y|\theta_j)$, the integrand in (\ref{eq:avgrisk}) is at least
\begin{align}
\alpha_{j_1}f(y|\theta_{j_1})\rho(\vartheta-\theta_{j_1})+\alpha_{j_2}
f(y|\theta_{j_2})\rho(\vartheta-\theta_{j_2})&\ge\underline{w}(y)
[\rho(\vartheta-\theta_{j_1})+\rho(\theta_{j_2}-\vartheta)]\nonumber\\
&\ge2\underline{w}(y)\rho\left(\frac{\theta_{j_2}-\theta_{j_1}}{2}\right)
\nonumber\\
&\ge2\underline{w}(y)\rho_\Delta,
\end{align}
where the first inequality uses the symmetry of $\rho$, the second one is by
convexity, and the third one follows from (\ref{eq:rhoDelta}), since
$\|(\theta_{j_2}-\theta_{j_1})/2\|\ge\Delta/2$. Integration over $y$ yields
(\ref{eq:convex}).
\end{proof}

\begin{remark}
For $k=1$ and $d=1$, Proposition~\ref{prop:convex} has two test points, and
it states that the maximum risk of every estimator is at least
$2\rho_\Delta\int\min\{\alpha_0f(y|\theta_0),\alpha_1f(y|\theta_1)\}\dd\mu(y)$.
In this case, it reduces to the two-point bound of
\cite[Theorem~1]{Merhav24}. Proposition~\ref{prop:pigeon} with $M=2$ gives
the same bound without the factor of $2$. For $k\ge2$, Proposition~\ref{prop:convex} is
restricted to $M=k+1$ test points, whereas Proposition~\ref{prop:pigeon} allows
any number of test points and holds for every loss function, without
convexity or symmetry.
\end{remark}

\begin{remark}[Exact Bayes risk under a discrete prior]
\label{rem:exactbayes}
Minimizing the integrand of (\ref{eq:avgrisk}) over the candidates for each $y$,
we obtain, for $M\ge k+1$ test points,
\begin{equation}
\sup_{\theta\in\Theta}\E_\theta\left\{\min_i\rho(\hat{\theta}_i(Y)-\theta)
\right\}\ge\int_{\mathcal{Y}}\Upsilon_k(y)\dd\mu(y),\quad
\Upsilon_k(y)=\min_{\vartheta_1,\ldots,\vartheta_k\in\reals^d}\sum_{j=0}^{M-1}
\alpha_jf(y|\theta_j)\min_{1\le i\le k}\rho(\vartheta_i-\theta_j).
\end{equation}
The right-hand side is the Bayes $k$-list risk under the discrete prior
$\alpha$ on the test points. For $k=1$ and $M=2$, it is the starting point of
\cite[Section~4.1]{Merhav24}, namely, the integral of the pointwise minimum
over the estimate, which is the Bayes risk under the two-point prior; in
\cite{Merhav24}, this integral is further lower bounded. In general,
$\Upsilon_k(y)$ is the minimum cost of
$k$-point quantization of the discrete measure that assigns the weight
$\alpha_jf(y|\theta_j)$ to $\theta_j$. It is the tightest of the three bounds
of this section, but it is a numerical optimization problem rather than a
formula. (The minimum is over all of $\reals^d$, so that the bound holds also
for candidates outside $\Theta$, as stated in Section~\ref{sec:setup}.) For
$d=1$ and $\rho(x)=x^2$, the optimal candidates partition the ordered test points into $k$ groups of consecutive
points, and $\Upsilon_k(y)$ can be computed exactly by dynamic programming.
\end{remark}

\subsection{Local Asymptotic Versions for the Gaussian Location Model}
\label{subsec:local}

Consider a sequence of models in which $Y=(Y_1,\ldots,Y_n)$ consists of $n$
observations, and let $\theta^\circ$ be an interior point of $\Theta$.
Following \cite{Merhav24}, we measure the local difficulty of $k$-list
estimation at $\theta^\circ$ by the local asymptotic minimax risk
\begin{equation}
\label{eq:lam}
\mathcal{R}_k(\theta^\circ)=\lim_{\delta\downarrow0}\liminf_{n\to\infty}
\inf_{\hat{\theta}_1,\ldots,\hat{\theta}_k}n\cdot\sup_{\|\theta-\theta^\circ\|\le
\delta}\E_\theta\left\{\min_{1\le i\le k}\rho(\hat{\theta}_i(Y)-\theta)\right\},
\end{equation}
where the infimum is over all $k$-list estimators based on $Y_1,\ldots,Y_n$.
This is the criterion of \cite{Merhav24} with the normalizing sequence $n$,
which is appropriate for the regular models considered here. We also use the
version with shrinking neighborhoods, in the spirit of H\'ajek and Le~Cam
\cite{LeCam86,vdV98},
\begin{equation}
\label{eq:lamshrink}
\mathcal{R}_k^\circ(\theta^\circ)=\lim_{c\to\infty}\liminf_{n\to\infty}
\inf_{\hat{\theta}_1,\ldots,\hat{\theta}_k}n\cdot\sup_{\|\theta-\theta^\circ\|\le
c/\sqrt{n}}\E_\theta\left\{\min_{1\le i\le k}\rho(\hat{\theta}_i(Y)-\theta)
\right\}.
\end{equation}
For every $c$ and $\delta$, the ball of radius $c/\sqrt{n}$ is contained in
the ball of radius $\delta$ for all large $n$, and so
$\mathcal{R}_k^\circ(\theta^\circ)\le\mathcal{R}_k(\theta^\circ)$. All the lower
bounds derived below use test points within distance $O(1/\sqrt{n})$ from
$\theta^\circ$, and therefore they hold for $\mathcal{R}_k^\circ(\theta^\circ)$,
and a fortiori for $\mathcal{R}_k(\theta^\circ)$.

Let $d=1$ first, let $\rho(x)=x^2$, and let $Y_1,\ldots,Y_n$ be i.i.d.\
$\mathcal{N}(\theta,\sigma^2)$. Let $\bar{y}$ denote the sample mean, and let
$y\mapsto(\sqrt{n}\,\bar{y},w)$, $w\in\reals^{n-1}$, be an orthogonal change of
coordinates of $\reals^n$, where $w$ collects the coordinates of $y$ in an
orthonormal basis of the subspace orthogonal to $(1,\ldots,1)$. In the new
coordinates, $\sqrt{n}\,\bar{Y}\sim\mathcal{N}(\sqrt{n}\,\theta,\sigma^2)$ and
$W\sim\mathcal{N}(0,\sigma^2I_{n-1})$ are independent, and the distribution of
$W$ does not depend on $\theta$. Since $\Sk$ is positively homogeneous, the
factor $\phi_\sigma(w)$ (with $d=n-1$ in (\ref{eq:phisigma})) can be taken out of
$\Sk$, and by Tonelli's theorem, integrating it out over $w$ shows that the
list-error probability (\ref{eq:listerror}) is the same as in the model where
only $\bar{Y}\sim\mathcal{N}(\theta,\sigma^2/n)$ is observed. (This concerns
only the evaluation of $P_k$: Proposition~\ref{prop:pigeon} applies to every
list based on all of $Y$.) The same reduction applies for general $d$ below.

Fix $\beta>0$ and choose the $M$ test points
$\theta_j=\theta^\circ+(j-(M-1)/2)\beta\sigma/\sqrt{n}$, $j=0,\ldots,M-1$, with
equal weights $\alpha_j=1/M$. Changing the integration variable to
standardized units (i.e., dividing by $\sigma/\sqrt{n}$), the list-error
probability (\ref{eq:listerror}) equals $G_{M,k}(\beta;1)/M$, where $G_{M,k}$ is
defined in (\ref{eq:GMk}), independently of $n$, $\sigma$ and $\theta^\circ$. With
$\Delta=\beta\sigma/\sqrt{n}$, so that $\rho_\Delta=\beta^2\sigma^2/(4n)$,
Proposition~\ref{prop:pigeon} gives, for every $c\ge(M-1)\beta\sigma/2$,
\begin{equation}
n\cdot\sup_{|\theta-\theta^\circ|\le c/\sqrt{n}}\E_\theta\left\{\min_i(
\hat{\theta}_i-\theta)^2\right\}\ge\sigma^2\cdot\frac{\beta^2}{4}\cdot
\frac{G_{M,k}(\beta;1)}{M}.
\end{equation}
By Lemma~\ref{lem:largeM}, $G_{M,k}(\beta;1)/M\to2Q(k\beta/2)$ as $M\to\infty$,
and so, substituting $u=k\beta/2$ and maximizing over $u$,
\begin{equation}
\label{eq:localpigeon}
\mathcal{R}_k(\theta^\circ)\ge\mathcal{R}_k^\circ(\theta^\circ)\ge
\frac{\sigma^2}{k^2}\sup_{u\ge0}\{2u^2Q(u)\}\approx\frac{0.3314\,\sigma^2}{k^2}.
\end{equation}
For $k=1$, this coincides with the constant $0.3314$ obtained in
\cite[Example~4]{Merhav24}. For finite $M$, by (\ref{eq:Gexact}),
$G_{M,k}(\beta;1)/M=2Q(k\beta/2)(M-k)/M$, and so the same choice of $\beta$
gives exactly $(M-k)/M$ times the right-hand side of (\ref{eq:localpigeon}).
Similarly, Proposition~\ref{prop:convex} with
$M=k+1$ equally spaced test points and equal weights gives the constant
$4\sup_u\{u^2Q(u)\}/(k^2(k+1))\approx0.6629/(k^2(k+1))$, because the minimum
of $k+1$ equally spaced Gaussian densities is, at every point, the density
whose mean is farthest away, and its integral equals $2Q(k\beta/2)$. For $k=1$,
this equals (\ref{eq:localpigeon}), and for $k\ge2$, it is smaller. Thus, the
advantage of Proposition~\ref{prop:convex} is confined to a small number of
test points, where it is twice as large as Proposition~\ref{prop:pigeon}
(Table~\ref{tab:testpoints}).

For general $d$, let $Y_1,\ldots,Y_n$ be i.i.d.\ $\mathcal{N}(\theta,\sigma^2I_d)$
and $\rho(x)=\|x\|^2$, and take the test points
$\theta^\circ+(\sigma/\sqrt{n})\beta\lambda$, $\lambda\in\mathcal{T}_R$, with
$\mathcal{T}_R$, $\eta$, $\kappa_{\mathcal{L}}$ and $b_k$ as in
Subsection~\ref{subsec:zzvec}, and equal weights. Here, the minimum distance
between test points, which plays the role of $\Delta$ in
Proposition~\ref{prop:pigeon}, is $\Delta=2\beta\eta\sigma/\sqrt{n}$, and so
$\rho_\Delta=\beta^2\eta^2\sigma^2/n$. For each fixed $R$, the
test points lie within distance $\sigma\beta R/\sqrt{n}$ from $\theta^\circ$. By
Proposition~\ref{prop:pigeon}, Lemma~\ref{lem:W}(b), and Step~(iii) of the
proof of Corollary~\ref{cor:zzvecgauss}, taking first $n\to\infty$ and
$c\to\infty$ for fixed $R$, and then $R\to\infty$,
\begin{equation}
\mathcal{R}_k^\circ(\theta^\circ)\ge\sigma^2\beta^2\eta^2\Prob\{\|Z\|>b_k\beta\}
\end{equation}
for every $\beta>0$. Substituting $u=b_k\beta$ and maximizing over $u$,
\begin{equation}
\label{eq:localvec}
\mathcal{R}_k(\theta^\circ)\ge\mathcal{R}_k^\circ(\theta^\circ)\ge
\sigma^2\kappa_{\mathcal{L}}^{2/d}k^{-2/d}\sup_{u\ge0}\left\{u^2\Prob\{\|Z\|>u\}
\right\}.
\end{equation}
For $d=1$ and $\mathcal{L}=\mathbb{Z}$, the supremum is
$\sup_u2u^2Q(u)\approx0.3314$, and (\ref{eq:localvec}) coincides with
(\ref{eq:localpigeon}). For $d=2$, $\Prob\{\|Z\|>u\}=\mathrm{e}^{-u^2/2}$, the supremum
is $2/\mathrm{e}\approx0.7358$, and with the hexagonal lattice, (\ref{eq:localvec})
becomes approximately $0.6673\,\sigma^2/k$, as compared to the exact value
$D_{k,2}\sigma^2$ (Remark~\ref{rem:localgauss} below), e.g., $2\sigma^2$ for
$k=1$ and $1.3634\,\sigma^2$ for $k=2$.

\begin{remark}[Exact local values in the Gaussian location model]
\label{rem:localgauss}
For i.i.d.\ $\mathcal{N}(\theta,\sigma^2I_d)$ observations and
$\rho(x)=\|x\|^2$, we have
$\mathcal{R}_k(\theta^\circ)=\mathcal{R}_k^\circ(\theta^\circ)=\sigma^2D_{k,d}$.
Indeed, the list $\bar{Y}-\sigma c_i^*/\sqrt{n}$, $i=1,\ldots,k$, has risk
$\sigma^2D_{k,d}/n$ at every $\theta$, which gives
$\mathcal{R}_k(\theta^\circ)\le\sigma^2D_{k,d}$. For the converse, it suffices to
lower bound $\mathcal{R}_k^\circ(\theta^\circ)$. A list based on all of $Y$ is
a randomized list based on $\bar{Y}$, since the remaining coordinates $W$ are
independent of $\bar{Y}$ and their distribution does not depend on $\theta$.
Hence, by this reduction to $\bar{Y}$, with randomized lists, and by scaling, $n$ times the maximum risk over the ball of radius
$c/\sqrt{n}$ does not depend on $n$, and it equals the minimax risk $\varpi(c)$ of the
problem of $k$-list estimation, by possibly randomized lists, of
$u\in\reals^d$, $\|u\|\le c$, from $\mathcal{N}(u,\sigma^2I_d)$. Take the prior $\mathcal{N}(0,\tau^2I_d)$
conditioned on $\|u\|\le c$, and project the candidates onto this ball, which
can only reduce the error inside it. Writing the unconditioned Gaussian
prior as a mixture of its restrictions to the ball and to its complement, and
using the proof of Proposition~\ref{prop:gauss} for the unconditioned prior,
we obtain
$\varpi(c)\ge\sigma^2\tau^2D_{k,d}/(\sigma^2+\tau^2)-\E\{(\|V\|+c)^2
1\{\|V\|>c\}\}$, where $V\sim\mathcal{N}(0,\tau^2I_d)$. Letting $c\to\infty$ and
then $\tau\to\infty$ gives $\mathcal{R}_k^\circ(\theta^\circ)\ge
\sigma^2D_{k,d}$.
\end{remark}

Table~\ref{tab:testpoints} lists the three local bounds for $d=1$ and finite
$M$, with equal weights and with $\beta$ optimized numerically, together with
the exact local minimax value $D_k$. In this example, the exact Bayes risk of
Remark~\ref{rem:exactbayes} increases towards $D_k$ as $M$ grows; we have not
proved that it converges to $D_k$.

\begin{table}[t]
\centering
\begin{tabular}{|c|c|c|c|c|c|}
\hline
list & number of & exact Bayes risk, & pigeonhole bound & convexity bound &
exact\\
size $k$ & test points $M$ & Remark~\ref{rem:exactbayes} &
Prop.~\ref{prop:pigeon} & Prop.~\ref{prop:convex} & value $D_k$\\
\hline
1 & 2 & 0.4795 & 0.1657 & 0.3314 & 1\\
1 & 4 & 0.7337 & 0.2486 & -- & 1\\
1 & 10 & 0.8905 & 0.2983 & -- & 1\\
1 & 25 & 0.9550 & 0.3182 & -- & 1\\
\hline
2 & 3 & 0.0872 & 0.0276 & 0.0552 & 0.3634\\
2 & 8 & 0.2277 & 0.0621 & -- & 0.3634\\
2 & 20 & 0.2923 & 0.0746 & -- & 0.3634\\
2 & 50 & 0.3255 & 0.0795 & -- & 0.3634\\
\hline
3 & 4 & 0.0275 & 0.0092 & 0.0184 & 0.1902\\
3 & 12 & 0.1197 & 0.0276 & -- & 0.1902\\
3 & 30 & 0.1524 & 0.0331 & -- & 0.1902\\
3 & 75 & 0.1703 & 0.0354 & -- & 0.1902\\
\hline
\end{tabular}
\caption{Lower bounds on the local asymptotic minimax $k$-list mean squared
error $\mathcal{R}_k(\theta^\circ)$ (in units of $\sigma^2$) in the scalar Gaussian
location model, based on $M$ equally spaced test points with equal weights,
with the spacing $\beta$ optimized numerically for each entry. The third
column is the exact Bayes $k$-list risk under the discrete prior on the test
points (Remark~\ref{rem:exactbayes}), computed by dynamic programming.
Proposition~\ref{prop:convex} applies only to $M=k+1$ (``--'' marks the other
cases). The last column is the exact value (Remark~\ref{rem:localgauss}).}
\label{tab:testpoints}
\end{table}

\section{Numerical Comparison}
\label{sec:numerical}

All examples in this section are for $d=1$.

\paragraph{Entropy power versus Fisher information.}
Under the assumptions of Corollary~\ref{cor:vt}, the bound
(\ref{eq:entropy}) is always at least as tight as the list Van Trees bound, which is derived from it
by Stam's and Jensen's inequalities; by the equality conditions in (F2) and
in Jensen's inequality, the two coincide only for Gaussian posteriors whose Fisher information does not
depend on $y$. In the degenerate case without observations, where the bounds
become bounds on the quantization error $D_k(g)$ of a density $g$, the gap is
moderate for unimodal densities. For example, for $k=2$ and the Laplace
density $\frac{1}{2}\mathrm{e}^{-|\theta|}$, for which $N(g)=2\mathrm{e}/\pi$ and $J(g)=1$, we
have $D_2(g)=1$, as compared to $N(g)/4\approx0.4326$ and $1/(4J(g))=0.25$, and
for the logistic density $\mathrm{e}^{-\theta}/(1+\mathrm{e}^{-\theta})^2$, for which
$N(g)=\mathrm{e}^3/(2\pi)$ and $J(g)=1/3$, we have $D_2(g)\approx1.3681$, as compared to
$0.7992$ and $0.75$. For
multimodal densities, the gap is large (Table~\ref{tab:separated}), since the
Fisher information is a local quantity, insensitive to ambiguity between
distant modes.

\paragraph{The scalar list CZZ bound in the Gaussian location model.}
For $\sigma=1$ and a flat prior (edge effects neglected), the scalar list CZZ
bound (\ref{eq:zz}) equals $1/k^3$ with $M=k+1$ (Remark~\ref{rem:kplus1}), and at
least $1/k^2$ with the supremum over $M$ (Corollary~\ref{cor:zzgauss}), as
compared to the exact value $D_k$ (Table~\ref{tab:Dk}). In fact, it equals
$1/k^2$, for every prior. Indeed, by (\ref{eq:zzprob}), the expression in the
square brackets of (\ref{eq:zz}) is at most $\Prob\{\epsilon\ge\Delta/2\}$ for
every $k$-list estimator, and for the list $\hat{\theta}_i(Y)=Y+(2i-k-1)\Delta/2$,
$i=1,\ldots,k$, we have, up to an event of probability zero, $\epsilon\ge
\Delta/2$ if and only if $|Y-\theta|\ge k\Delta/2$, so that
$\Prob_\theta\{\epsilon\ge\Delta/2\}=2Q(k\Delta/2)$ for every $\theta$.
Hence, the bound is at most $\int_0^\infty\Delta Q(k\Delta/2)\dd\Delta=1/k^2$,
and equality follows from Corollary~\ref{cor:zzgauss}. The ratio between the exact value and the bound is thus
$k^2D_k$ (Table~\ref{tab:Dk}).

\begin{figure}[t]
\centering
\includegraphics[width=\textwidth]{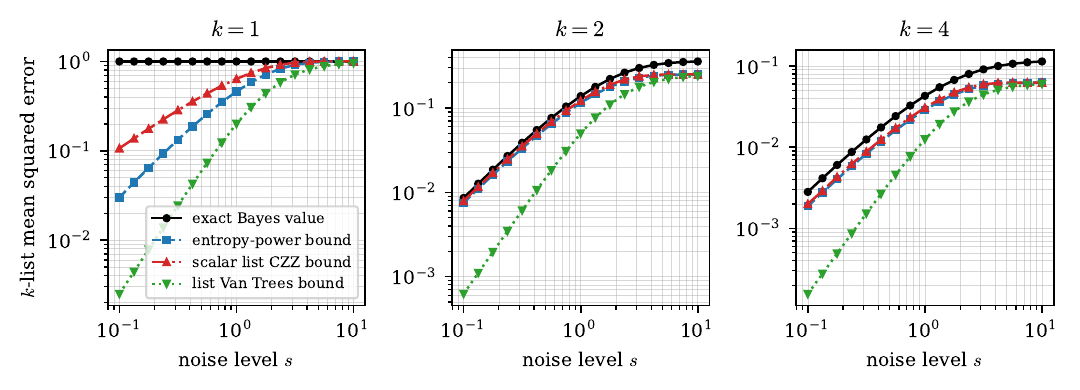}
\caption{The model (\ref{eq:squaremodel}): the exact Bayes $k$-list mean
squared error and three lower bounds as functions of the noise level $s$, for
$k=1,2,4$. The exact value and the entropy-power bound were computed on grids
in $\theta$ (step $\min\{0.004,s/40\}$) and $y$ (step $s/10$), with exact
$k$-point quantization of the discretized posterior by dynamic programming.
In the scalar list CZZ bound, the prior was truncated to $|\theta|\le6.5$, the
anchor grid has step $0.02$, the $y$-grid step $s/8$, and the $\Delta$-grid
covers $(0,13)$ with step $0.04$, and for each $\Delta$, the supremum over $M$ was taken over
$M\in\{k+1,2k+2,4k+4\}$ and the limit $M\to\infty$, which was computed from the
periodicity of the infinite grid of hypotheses in the anchor (average over
anchor offsets with step at most $0.01$). Refining the grids changed the
values by at most $10^{-4}$ in the cases checked.}
\label{fig:square_s}
\end{figure}

\begin{figure}[t]
\centering
\includegraphics[width=0.55\textwidth]{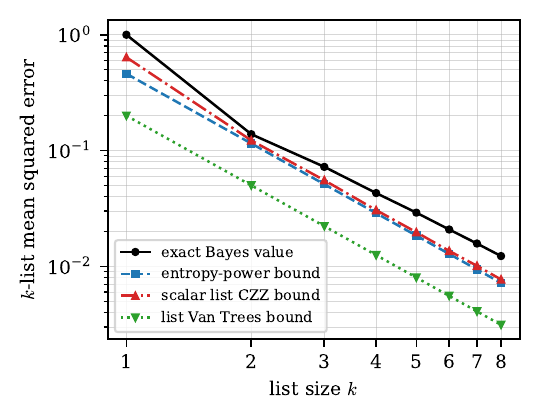}
\caption{The model (\ref{eq:squaremodel}) with $s=1$: the exact Bayes
$k$-list mean squared error and the three lower bounds as functions of the
list size $k$ (computed as in Figure~\ref{fig:square_s}).}
\label{fig:square_k}
\end{figure}

\paragraph{A model with ambiguity.}
To compare the bounds in a situation with ambiguity, consider the model
\begin{equation}
\label{eq:squaremodel}
\theta\sim\mathcal{N}(0,1),\qquad Y=\theta^2+sU,\qquad U\sim\mathcal{N}(0,1),
\end{equation}
where $U$ is independent of $\theta$ and $s>0$. Since $Y$ carries no
information on the sign of $\theta$, the posterior is symmetric and, for $Y$
sufficiently large, bimodal. Here,
\begin{equation}
\frac{\partial}{\partial\theta}\ln[p(\theta)f(y|\theta)]=-\theta+
\frac{2\theta(y-\theta^2)}{s^2},
\end{equation}
and since $Y-\theta^2=sU$ is independent of $\theta$, with $\E\{U\}=0$,
$\E\{U^2\}=1$ and $\E\{\theta^2\}=1$, we have
$J_{\rm B}=\E\{(-\theta+2\theta U/s)^2\}=1+4/s^2$. Figure~\ref{fig:square_s}
compares the exact Bayes $k$-list mean squared error,
$\E\{D_k(\pi(\cdot|Y))\}$, with the entropy-power bound (\ref{eq:entropy}), the
scalar list CZZ bound (\ref{eq:zz}), and the list Van Trees bound
$1/(k^2J_{\rm B})$, as functions of $s$ for $k=1,2,4$, and
Figure~\ref{fig:square_k} shows the same quantities as functions of $k$ for
$s=1$. For $k=1$, the exact value is $1=\E\{\theta^2\}$, because the posterior
is symmetric and hence the posterior mean vanishes.

In this example, the scalar list CZZ bound is the tightest of the three
bounds at all noise levels and list sizes computed (for $k=1$ and the computed values $s\ge5.6$, it
agrees with the entropy-power bound to within $10^{-2}$). For $k=1$, its
advantage over the entropy-power bound is large: the single estimate must be
placed between the two modes, and the cost of this compromise is captured
well by the hypothesis testing argument behind the CZZ bound. For $k\ge2$,
one candidate can be placed near each mode, and what remains is essentially
the error within the modes, which is the regime in which the entropy-power
bound is nearly tight (Example~\ref{ex:mixture}); accordingly, for $k\ge2$, the
two bounds are within about $8\%$ of each other, and for small $s$, both are
close to the exact value (e.g., for $s=0.1$ and $k=2$, the scalar list CZZ
bound is $0.0079$, and the exact value is $0.0086$). As $s$ grows, the
posterior approaches the Gaussian prior, and the ratio between the exact value
and the bounds approaches $k^2D_k$, as in the Gaussian location model. The
list Van Trees bound is the weakest throughout, since the Fisher information
does not see the ambiguity of the sign. This is a single family of examples,
and it should not be taken as evidence of a general ordering; we are not aware
of a general ordering between the entropy-power and the list CZZ bounds.

\paragraph{A threshold example: frequency estimation.}
Consider the estimation of the frequency of a complex sinusoid from $n$
noisy samples,
\begin{equation}
\label{eq:freqmodel}
\theta\sim\mathcal{N}(0,1),\qquad Y_m=\sqrt{\frac{\mathrm{SNR}}{n}}
\left(\cos\frac{m\theta}{2},\sin\frac{m\theta}{2}\right)+Z_m,\qquad
m=1,\ldots,n,
\end{equation}
where $Z_1,\ldots,Z_n$ are independent $\mathcal{N}(0,I_2)$ random vectors,
independent of $\theta$, and $\mathrm{SNR}>0$ is the total signal-to-noise
ratio. This is a simplified version, with known amplitude and phase, of the
discrete-time single-tone model of \cite{RB74}, where the threshold effect of
a maximum likelihood algorithm based on the discrete Fourier transform was
analyzed. The signal is periodic in $\theta$ with period $4\pi$; we use the
frequency $\theta/2$ rather than $\theta$ so that this periodicity causes no
ambiguity in practice, since $\Prob\{|\theta|\ge2\pi\}<10^{-9}$.

\begin{figure}[t]
\centering
\includegraphics[width=\textwidth]{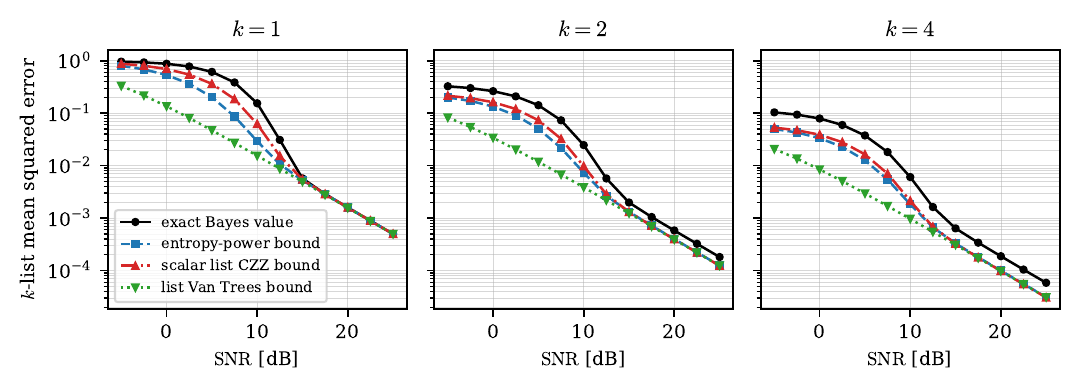}
\caption{The frequency estimation model (\ref{eq:freqmodel}) with $n=8$: the
exact Bayes $k$-list mean squared error and three lower bounds as functions
of the SNR, for $k=1,2,4$. The exact value and the entropy-power bound were
estimated by Monte Carlo simulation with $1.2\times10^5$ samples of
$(\theta,Y)$, the posterior being computed on a grid in $\theta$ with exact
$k$-point quantization by dynamic programming. The scalar list CZZ bound was
estimated by Monte Carlo simulation with $10^4$ samples, by writing the
integral over the anchor and the observation in (\ref{eq:zzprob}) as an
expectation with respect to the mixture of the $M$ hypotheses, with $100$
logarithmically spaced values of $\Delta$ in $[10^{-3},8]$ and
$M\in\{(k+1)2^l:~l=0,\ldots,6\}$ (the value of $M$ for each $\Delta$ was chosen
on an independent pilot sample). The relative standard errors are below
$2\%$ for the exact value and the entropy-power bound, and below $4\%$ (below
$1.5\%$ for $\mathrm{SNR}\ge15$~dB) for the scalar list CZZ bound. At high SNR and
$k=1$, the estimates of the scalar list CZZ bound and of the exact value
nearly coincide, and, owing to the Monte Carlo error, the plotted bound may
lie slightly above the plotted exact value.}
\label{fig:freq}
\end{figure}

The Bayesian Fisher information is computed as follows. Let $\mu_m(\theta)$
denote the noiseless part of $Y_m$ in (\ref{eq:freqmodel}), and let
\begin{equation}
\mu_m'(\theta)=\sqrt{\frac{\mathrm{SNR}}{n}}\cdot\frac{m}{2}\left(
-\sin\frac{m\theta}{2},\cos\frac{m\theta}{2}\right)
\end{equation}
be its derivative, so that
$\|\mu_m'(\theta)\|^2=\mathrm{SNR}\cdot m^2/(4n)$ for every $\theta$. Since
$\ln p(\theta)=-\theta^2/2+\mathrm{const}$ and $\ln
f(y|\theta)=-\frac{1}{2}\sum_{m=1}^n\|y_m-\mu_m(\theta)\|^2+\mathrm{const}$,
\begin{equation}
\frac{\partial}{\partial\theta}\ln[p(\theta)f(Y|\theta)]=-\theta+\sum_{m=1}^n
\langle Y_m-\mu_m(\theta),\mu_m'(\theta)\rangle=-\theta+\sum_{m=1}^n\langle
Z_m,\mu_m'(\theta)\rangle.
\end{equation}
Given $\theta$, the terms $\langle Z_m,\mu_m'(\theta)\rangle$ are independent
with zero mean and variances $\|\mu_m'(\theta)\|^2$, so that, upon squaring,
the cross terms have zero expectation, and
\begin{equation}
J_{\rm B}=\E\{\theta^2\}+\sum_{m=1}^n\frac{\mathrm{SNR}\cdot m^2}{4n}=
1+\frac{\mathrm{SNR}\cdot(n+1)(2n+1)}{24},
\end{equation}
where we used $\sum_{m=1}^nm^2=n(n+1)(2n+1)/6$. At high SNR, the posterior is
nearly Gaussian, and the $k$-list mean squared error is close to
$D_k/J_{\rm B}$. At low SNR, the posterior has several pronounced peaks,
corresponding to the main lobe and the sidelobes of the periodogram, and the
mean squared error rises sharply above $D_k/J_{\rm B}$: this is the threshold
effect discussed in Section~\ref{sec:intro}. Figure~\ref{fig:freq} shows the
exact Bayes $k$-list mean squared error and the three lower bounds for $n=8$
and $k=1,2,4$, as functions of the SNR in decibels.

The figure displays the threshold behavior: as the SNR decreases, the exact
value departs from its high-SNR asymptote $D_k/J_{\rm B}$, and the departure
is milder for longer lists. For example, at $12.5$~dB, the ratio between the
exact value and $D_k/J_{\rm B}$ is about $3.6$ for $k=1$, $1.7$ for $k=2$, and
$1.6$ for $k=4$, and at $10$~dB, it is about $10$, $4.4$ and $3.3$,
respectively: with a list, the ambiguity among a few peaks is largely
resolved, so that the threshold moves to a lower SNR. The list Van Trees bound
does not see the threshold at all. The entropy-power bound and the scalar list
CZZ bound both capture it, and below the threshold, the scalar list CZZ bound
is the tighter of the two for all three list sizes. Above the threshold, for
$k=1$, all three bounds essentially coincide with the exact value, whereas for
$k\ge2$, they all fall short of it by the factor $k^2D_k$, as in the Gaussian
location model.

\section{Discussion and Open Problems}
\label{sec:discussion}

\paragraph{Why covariance-type bounds do not extend.}
Let $d=1$, and let $\tilde{\theta}(y,\theta)$ denote the candidate nearest to
$\theta$, so that $\epsilon=|\tilde{\theta}(Y,\theta)-\theta|$. The bounds of the
Weiss--Weinstein family \cite{WW85,WW88}, which includes the Van Trees and
Bobrovsky--Zakai bounds, use a function $\psi(y,\theta)$ with
\begin{equation}
\label{eq:psicond}
\int_{\reals}\psi(y,\theta)\pi(\theta|y)\dd\theta=0\quad\text{for every }y,
\end{equation}
so that $\E\{(\hat{\theta}(Y)-\theta)\psi(Y,\theta)\}=-\E\{\theta\psi(Y,\theta)\}$
does not depend on the estimator, and then apply the Cauchy--Schwarz
inequality. The Van Trees bound uses
$\psi=\partial\ln[p(\theta)f(y|\theta)]/\partial\theta$, and the
Weiss--Weinstein bound uses
\begin{equation}
\psi(y,\theta)=L^\xi(y;\theta+\varsigma,\theta)-L^{1-\xi}(y;\theta-\varsigma,
\theta),\qquad L(y;\theta',\theta)=\frac{p(\theta')f(y|\theta')}{p(\theta)
f(y|\theta)},
\end{equation}
with $\xi\in(0,1)$ and $\varsigma>0$. For a list,
$\hat{\theta}$ is replaced by $\tilde{\theta}(y,\theta)$, and the key step fails:

\begin{lemma}
\label{lem:nopsi}
Let $k\ge2$, let $\Theta\subseteq\reals$ be an interval, fix $y$ with
$\pi(\theta|y)>0$ for all $\theta\in\Theta$, and let $\psi(y,\cdot)$ satisfy
(\ref{eq:psicond}) with $\int_{\reals}|\psi(y,\theta)|\pi(\theta|y)\dd\theta<\infty$.
If
\begin{equation}
\int_{\reals}\tilde{\theta}(y,\theta)\psi(y,\theta)\pi(\theta|y)\dd\theta=0
\end{equation}
for every choice of the candidates $\hat{\theta}_1(y),\ldots,\hat{\theta}_k(y)
\in\Theta$, then $\psi(y,\theta)=0$ for almost every $\theta\in\Theta$.
\end{lemma}

\begin{proof}
Let $\vartheta_1<\vartheta_2$ be two of the candidates and place the remaining
ones (if any) at $\vartheta_1$. Then
$\tilde{\theta}(y,\theta)=\vartheta_1+(\vartheta_2-\vartheta_1)1\{\theta>t\}$ for
almost every $\theta$, where $t=(\vartheta_1+\vartheta_2)/2$. By
(\ref{eq:psicond}), the assumption reduces to
$\int_t^\infty\psi(y,\theta)\pi(\theta|y)\dd\theta=0$. As $\vartheta_1<\vartheta_2$
range over $\Theta$, the midpoint $t$ ranges over the interior of $\Theta$, and
so the integrable function $\theta\mapsto\psi(y,\theta)\pi(\theta|y)$, which
vanishes outside $\Theta$, integrates to zero over every half-line
$(t,\infty)$ with $t$ in the interior of $\Theta$, hence over every subinterval
of $\Theta$. Thus, it vanishes almost everywhere, and since $\pi(\cdot|y)>0$ on
$\Theta$, so does $\psi(y,\cdot)$ on $\Theta$.
\end{proof}

Thus, a list version must bound, rather than cancel, an estimator-dependent
term. With $t_1(y)<\cdots<t_{k-1}(y)$ the midpoints between consecutive ordered
candidates, $\ell_j(y)$ the corresponding gaps, and
$\Psi(t|y)=\int_{-\infty}^t\psi(y,\theta)\pi(\theta|y)\dd\theta$, summation by parts
gives
\begin{equation}
\label{eq:wwidentity}
\E\{(\tilde{\theta}-\theta)\psi\}=-\E\{\theta\psi\}-\E\left\{
\sum_{j=1}^{k-1}\ell_j(Y)\Psi(t_j(Y)|Y)\right\}.
\end{equation}
For the Van Trees choice, $\Psi(t|y)=\pi(t|y)$, $-\E\{\theta\psi\}=1$, and the
subtracted term, a Riemann sum of the posterior density, approaches $1$ as the
candidates become dense, so that the bound degenerates. A list
Weiss--Weinstein bound would need $\psi$ for which the last term in
(\ref{eq:wwidentity}) is small uniformly over all lists; this is difficult
because distant candidates do not increase $\epsilon$, so the gaps are not
controlled by the error, although $\Psi(t|y)\to0$ as $t\to\pm\infty$ may help.
Whether this suffices, or whether one should rather start from the hypothesis
testing form of the bound, as in Theorem~\ref{thm:zz}, remains open. The
Barankin bound \cite{Barankin49} fails for a similar reason. More generally,
in view of Remark~\ref{rem:slb}, a lower bound of the form $F(\pi(\cdot|y))$
yields a list bound when one can control how much $F$ can decrease when the
posterior is conditioned on a $k$-valued random variable. Differential entropy
decreases by at most $\ln k$ on the average (Lemma~\ref{lem:mixture}), whereas
Fisher information may become infinite, since conditioning truncates the
posterior to a cell; this is why the list Van Trees bound is reached through
the entropy-power bound.

\paragraph{Non-Bayesian bounds.}
Every Bayesian bound, evaluated for any prior, lower bounds the maximum risk.
A Cram\'er--Rao type bound for a fixed $\theta$ would require a notion of
unbiasedness for lists, and we do not see a natural one; the natural
deterministic-parameter counterpart is asymptotic, and it is given by the
following local asymptotic minimax theorem. For $d=1$, let $Y_1,\ldots,Y_n$ be i.i.d.\ with
density $f_1(\cdot|\theta)$, let $\rho(x)=x^2$, and let
$\mathcal{R}_k^\circ(\theta^\circ)$ be as in (\ref{eq:lamshrink}).

\begin{theorem}
\label{thm:lan}
If the family $\{f_1(\cdot|\theta)\}$ is differentiable in quadratic mean at an
interior point $\theta^\circ$ of $\Theta$, with Fisher information
$J_1(\theta^\circ)>0$ (per observation), then $\mathcal{R}_k^\circ(\theta^\circ)\ge
D_k/J_1(\theta^\circ)$. The same holds for randomized lists.
\end{theorem}

The proof is given in Appendix~\ref{app:lan}. It uses local asymptotic
normality \cite[Theorem~7.2]{vdV98}, a truncation of the loss, and a uniform
prior on the local parameter, whose Bayes risks converge to those of the
limiting Gaussian shift experiment; the theorem for estimators
\cite[Theorem~8.11]{vdV98} does not apply directly, since the list loss
$\min_i(v_i-u)^2$ is not of the required form. For $k=1$,
Theorem~\ref{thm:lan} is the local asymptotic minimax bound $1/J_1(\theta^\circ)$
for the squared error \cite{LeCam86,vdV98}.

The matching upper bound holds under the following condition. Suppose that
there is an estimator $\hat{\theta}_n$ such that, for every $c$ and every
sequence $(u_n)$ with $|u_n|\le c$, under $\theta=\theta^\circ+u_n/\sqrt{n}$,
$\sqrt{n}(\hat{\theta}_n-\theta)$ converges in distribution to
$\mathcal{N}(0,1/J_1(\theta^\circ))$ and the sequence $n(\hat{\theta}_n-\theta)^2$
is uniformly integrable. Then the list
$\hat{\theta}_n-c_i^*/\sqrt{nJ_1(\theta^\circ)}$, $i=1,\ldots,k$, gives
$\mathcal{R}_k^\circ(\theta^\circ)\le D_k/J_1(\theta^\circ)$, by the continuity of
$v\mapsto\min_i(v-c_i^*)^2$, and so, by Theorem~\ref{thm:lan}, equality holds.
For the Gaussian location model, $J_1(\theta^\circ)=1/\sigma^2$, and equality
also follows from Remark~\ref{rem:localgauss}. With the fixed neighborhoods of
(\ref{eq:lam}), differentiability in quadratic mean at $\theta^\circ$ alone does
not suffice for equality. For example, let $\Theta=\reals$ and
$Y_i\sim\mathcal{N}(\Lambda(\theta),1)$, with
$\Lambda(\theta)=\theta+\theta^2\sin(1/\theta)$ for $\theta\ne0$ and
$\Lambda(0)=0$. Since $\Lambda$ is differentiable at $0$ with $\Lambda'(0)=1$,
the family is differentiable in quadratic mean at $0$, with $J_1(0)=1$.
Moreover, the sample mean satisfies the above condition at $\theta^\circ=0$,
since $|\Lambda(\theta)-\theta|\le\theta^2\le c^2/n$ for $|\theta|\le c/\sqrt{n}$,
and so $\mathcal{R}_k^\circ(0)=D_k$. However, every neighborhood of $0$ contains
the points $\vartheta'=1/(2\pi m)$, $m=1,2,\ldots$, at which $\Lambda$ is
infinitely differentiable, $\Lambda'(\vartheta')=0$, and
$\Lambda''(\vartheta')=-2/\vartheta'\ne0$. Near such a point, the observations
determine $\theta$ essentially only through $(\theta-\vartheta')^2$. To make
this precise, fix such a $\vartheta'$ and $\Delta_0>0$, and take the $k+1$ test
points $\theta_j=\vartheta'+j\Delta_0n^{-1/4}$, $j=0,\ldots,k$, with equal
weights. Since $\Lambda'(\vartheta')=0$, Taylor's theorem gives
$\sqrt{n}[\Lambda(\theta_j)-\Lambda(\vartheta')]=\frac{1}{2}\Lambda''(\vartheta')
j^2\Delta_0^2+O(n^{-1/4})$. As in Subsection~\ref{subsec:local}, the list-error
probability (\ref{eq:listerror}) is the same as when only the sample mean,
distributed as $\mathcal{N}(\Lambda(\theta),1/n)$, is observed, and so, in
standardized units and by dominated convergence, it tends to
\[
\frac{1}{k+1}\int_{\reals}\min_{0\le j\le k}\phi_1\left(z-\frac{1}{2}
\Lambda''(\vartheta')j^2\Delta_0^2\right)\dd z=\frac{2}{k+1}Q\left(\frac{|\Lambda''
(\vartheta')|k^2\Delta_0^2}{4}\right)>0
\]
as $n\to\infty$, where the equality holds since, at every $z$, the minimum is
attained at one of the two extreme centers, $j=0$ and $j=k$.
Proposition~\ref{prop:pigeon}, applied to the parameter set $[-\delta,\delta]$,
which contains the test points for all large $n$, with $\Delta=\Delta_0n^{-1/4}$
and $\rho_\Delta=\Delta_0^2n^{-1/2}/4$, therefore shows that $n$ times the
maximum risk over $[-\delta,\delta]$ is at least of the order of $n^{1/2}$.
Since every neighborhood of $0$ contains such points $\vartheta'$, we conclude
that $\mathcal{R}_k(0)=\infty$, whereas $\mathcal{R}_k^\circ(0)=D_k$.

\paragraph{Lower bounds for vector quantization.}
When $f(y|\theta)$ does not depend on $\theta$, the candidates are constant
vectors and $\E\{\epsilon^2\}$ is the mean squared error of a $k$-point vector
quantizer applied to a random vector with density $p$. Hence, the Bayesian
bounds also lower bound $D_k(p)$:
\begin{align}
\label{eq:q1}
D_k(p)&\ge\frac{d}{k^{2/d}}N_d(p),\\
\label{eq:q2}
D_k(p)&\ge\frac{d^2}{k^{2/d}J(p)},\\
\label{eq:q4}
D_k(p)&\ge\int_0^\infty2\eta^2\Delta\sup_{\mathcal{T}}\left[\frac{1}{|\mathcal{T}|}
\int_{\reals^d}\Sk\left\{p(a+\Delta\lambda):~\lambda\in\mathcal{T}\right\}\dd a
\right]\dd\Delta,
\end{align}
where, in (\ref{eq:q4}), $\mathcal{L}$, $\eta$ and $\mathcal{T}$ are as in
Theorem~\ref{thm:zzvec}. For $d=1$, the scalar list CZZ bound gives the
slightly sharper
\begin{equation}
\label{eq:q3}
D_k(p)\ge\int_0^\infty\frac{\Delta}{2}\sup_{M\ge k+1}\left[\frac{1}{M-1}
\int_{\reals}\Sk\left\{p(a+j\Delta):~0\le j\le M-1\right\}\dd a\right]\dd\Delta.
\end{equation}
These follow from Theorem~\ref{thm:entropy}, Corollary~\ref{cor:vt} and
Theorems~\ref{thm:zzvec} and~\ref{thm:zz}, respectively, upon integrating out
$y$. The bound (\ref{eq:q1}) is the Shannon lower bound (Remark~\ref{rem:slb});
we are not aware of (\ref{eq:q2})--(\ref{eq:q3}) in the quantization
literature. For the standard Gaussian density, (\ref{eq:q1}) and (\ref{eq:q2})
give $dk^{-2/d}$, and (\ref{eq:q4}) at least $d\kappa_{\mathcal{L}}^{2/d}k^{-2/d}$.
For the uniform density on $[0,1]$, for which the uniform quantizer is optimal and
$D_k=1/(12k^2)$, the bound (\ref{eq:q1}) gives $1/(2\pi ek^2)$, the bound
(\ref{eq:q2}) is void, since the density is discontinuous and $J(p)=\infty$,
whereas (\ref{eq:q3}) is tight. To see the latter, let $\nu_\Delta(a)$ be the
number of points of the infinite grid $\{a+j\Delta\}_{j\in\mathbb{Z}}$ in
$[0,1]$. It is periodic in $a$ with period $\Delta$, takes the values
$\lfloor1/\Delta\rfloor$ and $\lfloor1/\Delta\rfloor+1$, and
$\int_0^\Delta\nu_\Delta(a)\dd a=1$. For $a\in[1-(M-1)\Delta,0]$, the finite grid
$a,a+\Delta,\ldots,a+(M-1)\Delta$ contains all these points, and the integrand
of (\ref{eq:q3}) equals $\max\{\nu_\Delta(a)-k,0\}$. For the remaining values of
$a$ for which the integrand may be positive, which form a set of total length
at most $2$, it is bounded by $1/\Delta+1$. Dividing by $M-1$ and letting
$M\to\infty$, the expression in the square brackets of (\ref{eq:q3}) tends to
$\int_0^\Delta\max\{\nu_\Delta(a)-k,0\}\dd a$. If $\lfloor1/\Delta\rfloor\ge k$, this
equals $\int_0^\Delta[\nu_\Delta(a)-k]\dd a=1-k\Delta$, and otherwise,
$\nu_\Delta(a)\le k$ for all $a$, and it vanishes. In both cases, it equals
$(1-k\Delta)^+$, and so (\ref{eq:q3}) is at least
\begin{equation}
\int_0^{1/k}\frac{\Delta}{2}(1-k\Delta)\dd\Delta=\frac{1}{4k^2}-\frac{1}{6k^2}=
\frac{1}{12k^2}=D_k.
\end{equation}
Indeed, $(1-k\Delta)^+$ is exactly $\Prob\{\epsilon\ge\Delta/2\}$ for the uniform
quantizer, so that no step of the proof of Theorem~\ref{thm:zz} loses anything
in this case.

\paragraph{The gap in the constant.}
In the scalar Gaussian location model, the entropy-power bound, the list Van
Trees bound and the scalar list CZZ bound all give $\sigma^2/k^2$, whereas the
exact value is $\sigma^2D_k$, and $k^2D_k\to\sqrt{3}\pi/2\approx2.72$. This
gap cannot be closed by any bound that, like the scalar list CZZ bound, lower
bounds $\Prob\{\epsilon\ge t\}$ separately for each $t$ and then integrates.
Indeed, in the model $Y=\theta+\sigma Z$, $Z\sim\mathcal{N}(0,1)$, fix $t>0$ and
consider the list $\hat{\theta}_i(Y)=Y+(2i-k-1)t$, $i=1,\ldots,k$. Then, up
to an event of probability zero, $\epsilon\ge t$ if and only if $\sigma|Z|\ge kt$,
so that $\Prob_\theta\{\epsilon\ge t\}=2Q(kt/\sigma)$ for every $\theta$, and
hence under every prior. Therefore, if a function $\underline{P}(t)$ satisfies
$\underline{P}(t)\le\Prob\{\epsilon\ge t\}$ for every $k$-list estimator, then $\underline{P}(t)\le
2Q(kt/\sigma)$, and
\begin{equation}
\int_0^\infty2t\underline{P}(t)\dd t\le\int_0^\infty4tQ\left(\frac{kt}{\sigma}\right)
\dd t=\frac{\sigma^2}{k^2}.
\end{equation}
Thus, $\sigma^2/k^2$ is the best possible value in this class of bounds, which
includes the scalar list CZZ bound with any number of hypotheses, its
variants with other spacings of the hypotheses, and valley filling. The reason is that the list above depends
on $t$, whereas a single list must serve all values of $t$ simultaneously; a
bound that closes the gap must take this into account. The limiting factor
$\sqrt{3}\pi/2$ decomposes as $(\pi \mathrm{e}/6)\cdot(3\sqrt{3}/\mathrm{e})$. The first factor,
$\pi \mathrm{e}/6\approx1.42$, is the ratio between the normalized second moment of an
interval, $1/12$, and that of the Gaussian density, $1/(2\pi \mathrm{e})$, which is
implicit in (F1). The second factor, $3\sqrt{3}/\mathrm{e}\approx1.91$, reflects the
fact that a list has a \emph{fixed} size $k$, which is analogous to fixed-rate
coding, whereas the bound $H(q)\le\ln k$ only controls the Shannon entropy of
the cell index. In fixed-rate high-resolution quantization, the relevant
quantity is the R\'enyi entropy of order $1/3$ (order $d/(d+2)$ in dimension
$d$) \cite{Zador82,GL00}, and indeed, the asymptotic expression of
\cite{ZGSR26} involves the posterior functional
$(\int_{\reals^d}\pi(\theta|y)^{d/(d+2)}\dd\theta)^{(d+2)/d}$.

\paragraph{Open problems.}
\begin{enumerate}
\item Non-uniformly spaced hypotheses and valley filling in the list CZZ
bounds. By the discussion above, they cannot improve the constant in the
Gaussian location model, but they may tighten the bounds in other models.
\item For $d=1$, the constant $C_k=\inf_gD_k(g)J(g)$, where the infimum is over
densities $g$ with $J(g)<\infty$. By Theorem~\ref{thm:entropy} (applied
without observations) and (F2), $C_k\ge1/k^2$, and the proof of
Corollary~\ref{cor:vt} gives $\E\{\epsilon^2\}\ge C_k/J_{\rm B}$. Is
$C_k>1/k^2$ for $k\ge2$, and what is its value?
\item An analytical study of the threshold signal-to-noise ratio as a function
of $k$ in problems with a threshold effect, such as frequency and time-delay
estimation, beyond the numerical example of Section~\ref{sec:numerical}.
\item A list version of the Weiss--Weinstein bound (see the discussion
following Lemma~\ref{lem:nopsi}).
\end{enumerate}

\appendix
\section{Proof of the Inequality in (F2)}
\label{app:stam}

Let $X$ be a random vector with density $g$, a finite second moment, a
finite differential entropy and $J(g)<\infty$, let $Z\sim\mathcal{N}(0,I_d)$ be
independent of $X$, and for $t>0$, let $X_t=X+\sqrt{t}Z$. With a slight abuse
of notation, we write $h(\cdot)$, $N_d(\cdot)$ and $J(\cdot)$ for the
differential entropy, the entropy power and the Fisher information of the
density of a random vector. We use three standard facts.
\begin{enumerate}
\item[(a)] (Entropy power inequality \cite{Stam59,Blachman65,DCT91}.) Since
$N_d(\sqrt{t}Z)=t$ for $Z\sim\mathcal{N}(0,I_d)$, the entropy power inequality
gives $N_d(X_t)\ge N_d(X)+t$.
\item[(b)] (De Bruijn's identity in integral form.) For every $t>0$,
$h(X_t)-h(X)=\frac{1}{2}\int_0^tJ(X_s)\dd s$. For $d=1$, this is
\cite[Lemma~1]{Barron86}. For general $d$, it follows from two results of
\cite{EGK26}, whose hypotheses (finite $h(X)$, and $h(X+Y)<\infty$ for some
independent $Y$ with finite entropy) hold here with $Y=Z$, since $X+Z$ has a
finite second moment: the derivative of $h(X_s)$ with respect to $s$ equals
$J(X_s)/2$ for every $s>0$ \cite[Theorem~1.2]{EGK26}, and $h(X_s)\to h(X)$ as
$s\downarrow0$ \cite[Theorem~1.1]{EGK26}. Indeed, by (c) below, this derivative
is bounded by $J(X)/2$, so that $h(X_t)-h(X_s)=\frac{1}{2}\int_s^tJ(X_u)\dd u$ for
$0<s<t$, and letting $s\downarrow0$ gives (b).
\item[(c)] (Adding independent noise cannot increase Fisher information.)
For every $s>0$, $J(X_s)\le J(X)$. This is the data processing inequality for
the Fisher information matrix of the location family $\{X+\vartheta\}$
\cite{Zamir98}, since $X_s+\vartheta$ is obtained from $X+\vartheta$ by adding
noise that is independent of $X$ and of $\vartheta$; taking traces gives the
inequality for $J$. For $d=1$, see also \cite{Stam59,Blachman65}.
\end{enumerate}
By (b) and (c), $h(X_t)-h(X)\le tJ(X)/2$, and hence
\begin{equation}
N_d(X_t)=N_d(X)\mathrm{e}^{2[h(X_t)-h(X)]/d}\le N_d(X)\mathrm{e}^{tJ(X)/d}.
\end{equation}
Combining with (a),
\begin{equation}
N_d(X)+t\le N_d(X)\mathrm{e}^{tJ(X)/d}\quad\text{for every }t>0.
\end{equation}
Subtracting $N_d(X)$, dividing by $t$ and letting $t\downarrow0$, we obtain
$1\le N_d(X)J(X)/d$, which is the inequality in (F2). The argument does not
require de Bruijn's identity at $t=0$, i.e., the continuity of $J(X_s)$ at
$s=0$; it uses instead the continuity of $h(X_s)$ at $s=0$, which is part of
(b). For the Gaussian density, equality obviously holds; the converse, that
equality holds only for Gaussian densities, is proved in
\cite{Stam59,Carlen91}.

\section{Proof of Lemma~\ref{lem:W}(b)}
\label{app:W}

Throughout, $\Delta>0$ is fixed, and $B_k$ is as in (\ref{eq:bk}), so that, by
Lemma~\ref{lem:W}(a), $\mathcal{W}(\Delta)$ is contained in the ball of radius
$\Delta B_k$ around the origin. Equivalently, for every $y\in\reals^d$, the $k$
points of $\Delta\mathcal{L}$ nearest to $y$ are within distance $\Delta B_k$
from $y$. For $y\in\reals^d$, the \emph{$k$ largest numbers} are the $k$
largest among $\phi_\sigma(y-\Delta\lambda)$, $\lambda\in\mathcal{T}_R$, i.e.,
those of the $k$ points of $\Delta\mathcal{T}_R$ nearest to $y$. We use the
standard fact that the number of lattice points in a ball of radius $r$
around the origin is $\omega_dr^d/\mathrm{vol}(\mathcal{V})+O(r^{d-1})$ as
$r\to\infty$, which follows from the covering argument in the proof of
Lemma~\ref{lem:W}(a) and its counterpart for packing. In particular,
$|\mathcal{T}_R|$ grows like $R^d$, and the number of lattice points in a
spherical shell of a fixed width whose outer radius is at most $R$ is
$O(R^{d-1})$, uniformly in its inner radius.

\emph{Decomposition.} Since the sum of all the numbers integrates to
$|\mathcal{T}_R|$,
\begin{equation}
\frac{1}{|\mathcal{T}_R|}\int_{\reals^d}\Sk\left\{\phi_\sigma(y-\Delta\lambda):~
\lambda\in\mathcal{T}_R\right\}\dd y=1-\frac{1}{|\mathcal{T}_R|}\int_{\reals^d}
\Gamma_R(y)\dd y,
\end{equation}
where $\Gamma_R(y)$ is the sum of the $k$ largest numbers. It therefore suffices
to show that $\int\Gamma_R(y)\dd y=|\mathcal{T}_R|\cdot\Prob\{\sigma Z\in
\mathcal{W}(\Delta)\}+O(R^{d-1})$.

\emph{Interior points.} Call $\lambda\in\mathcal{T}_R$ \emph{interior} if
$\|\lambda\|\le R-2B_k$. Then every lattice point within distance $2B_k$ from
an interior $\lambda$ has norm at most $R$, and hence belongs to
$\mathcal{T}_R$. The number of non-interior points of $\mathcal{T}_R$ is
$O(R^{d-1})$, being the number of lattice points in a shell of width $2B_k$.
Let $\mathcal{U}_R$ be the union of the sets $\Delta\lambda+\mathcal{W}(\Delta)$
over all interior $\lambda$. If $y\in\Delta\lambda+\mathcal{W}(\Delta)$ for an
interior $\lambda$, then $\|y-\Delta\lambda\|\le\Delta B_k$, and the $k$ points
of $\Delta\mathcal{L}$ nearest to $y$ are within distance $\Delta B_k$ from $y$,
hence within $2\Delta B_k$ from $\Delta\lambda$, and so they all belong to
$\Delta\mathcal{T}_R$. Consequently, for $y\in\mathcal{U}_R$, the $k$ points of
$\Delta\mathcal{T}_R$ nearest to $y$ are the $k$ points of $\Delta\mathcal{L}$
nearest to $y$, and a point $\Delta\lambda'$ is one of them if and only if
$y\in\Delta\lambda'+\mathcal{W}(\Delta)$.

\emph{The integral over $\mathcal{U}_R$.} By the last observation,
\begin{equation}
\int_{\mathcal{U}_R}\Gamma_R(y)\dd y=\sum_{\lambda'\in\mathcal{T}_R}
\int_{\mathcal{U}_R\cap(\Delta\lambda'+\mathcal{W}(\Delta))}\phi_\sigma(y-
\Delta\lambda')\dd y.
\end{equation}
For an interior $\lambda'$, the set $\Delta\lambda'+\mathcal{W}(\Delta)$ is
contained in $\mathcal{U}_R$, and the term equals $\Prob\{\sigma Z\in
\mathcal{W}(\Delta)\}$. Each of the $O(R^{d-1})$ non-interior terms is between
$0$ and $1$.

\emph{The integral outside $\mathcal{U}_R$.} For $y\notin\mathcal{U}_R$,
$\Gamma_R(y)\le k\max_\lambda\phi_\sigma(y-\Delta\lambda)\le
k\sum_{\lambda\in\mathcal{T}_R}\phi_\sigma(y-\Delta\lambda)$, and so
\begin{equation}
\int_{\mathcal{U}_R^c}\Gamma_R(y)\dd y\le k\sum_{\lambda\in\mathcal{T}_R}
\Prob\{\Delta\lambda+\sigma Z\notin\mathcal{U}_R\}.
\end{equation}
Let $\lambda\in\mathcal{T}_R$ with $\|\lambda\|=R-3B_k-r$ for some $r>0$. If
$\|y-\Delta\lambda\|<\Delta r$, then each of the $k$ points $\Delta\lambda''$ of
$\Delta\mathcal{L}$ nearest to $y$ satisfies $\|\Delta\lambda''-y\|\le\Delta
B_k$, and hence $\|\lambda''\|<\|\lambda\|+r+B_k=R-2B_k$, i.e., $\lambda''$ is
interior. In particular, the nearest one of them, $\Delta\lambda''$, satisfies
$y\in\Delta\lambda''+\mathcal{W}(\Delta)\subseteq\mathcal{U}_R$. Therefore,
$\Prob\{\Delta\lambda+\sigma Z\notin\mathcal{U}_R\}\le\Prob\{\sigma\|Z\|\ge
\Delta r\}$. For the remaining points of $\mathcal{T}_R$, namely, those with
$\|\lambda\|>R-3B_k-1$, we use the trivial bound $1$; their number is
$O(R^{d-1})$. Grouping the other points according to the integer part of $r$,
each group is contained in a shell of width $1$, and hence contains
$O(R^{d-1})$ points, uniformly in the group, while
$\sum_{m=1}^\infty\Prob\{\sigma\|Z\|\ge\Delta m\}<\infty$. It follows that
$\int_{\mathcal{U}_R^c}\Gamma_R(y)\dd y=O(R^{d-1})$.

\emph{Conclusion.} Combining the last two paragraphs,
$\int\Gamma_R(y)\dd y=(|\mathcal{T}_R|-O(R^{d-1}))\Prob\{\sigma Z\in
\mathcal{W}(\Delta)\}+O(R^{d-1})$, and (\ref{eq:Wlimit}) follows by dividing by
$|\mathcal{T}_R|$ and letting $R\to\infty$.

\section{Proof of Theorem~\ref{thm:lan}}
\label{app:lan}

Write $J_1=J_1(\theta^\circ)$ and $\gamma_1=1/\sqrt{J_1}$, and denote by
$\mathcal{R}_c$ the expression in (\ref{eq:lamshrink}) before the limit
$c\to\infty$, with $\rho(x)=x^2$; $\mathcal{R}_c$ is non-decreasing in $c$, and
$\mathcal{R}_k^\circ(\theta^\circ)=\lim_{c\to\infty}\mathcal{R}_c$. For
$u\in\reals$, let $\theta_n(u)=\theta^\circ+u/\sqrt{n}$, which belongs to
$\Theta$ for all large $n$, let $\E_{n,u}$ denote expectation under
$\theta_n(u)$, and let
\[
\Xi_n(u)=\prod_{i=1}^n\frac{f_1(Y_i|\theta_n(u))}{f_1(Y_i|\theta^\circ)}.
\]
Since $\Xi_n(u)$ is the density, with respect to the distribution of $Y$ under
$\theta^\circ$, of the absolutely continuous part of the distribution of $Y$
under $\theta_n(u)$, we have, for every measurable $g\ge0$,
\begin{equation}
\label{eq:abscont}
\E_{n,u}\{g(Y)\}\ge\E_{n,0}\{g(Y)\Xi_n(u)\}.
\end{equation}
For $K>0$, $v=(v_1,\ldots,v_k)\in\reals^k$ and $u\in\reals$, define the
truncated list loss
\[
\mathcal{E}_K(v,u)=\min\left\{K,\min_{1\le i\le k}(v_i-u)^2\right\}.
\]
Given a list, let $T_n=(T_{n,1},\ldots,T_{n,k})$ with
$T_{n,i}=\sqrt{n}(\hat{\theta}_i(Y)-\theta^\circ)$, so that
$n\min_i(\hat{\theta}_i(Y)-\theta_n(u))^2=\min_i(T_{n,i}-u)^2\ge
\mathcal{E}_K(T_n,u)$.

\emph{Step 1: local asymptotic normality.} By \cite[Theorem~7.2]{vdV98},
applied to the restriction of the family to an open interval around
$\theta^\circ$, there are statistics $\zeta_n$ that converge in distribution to
$\mathcal{N}(0,J_1)$ under $\theta^\circ$, such that, for every fixed $u$,
$\ln\Xi_n(u)=u\zeta_n-u^2J_1/2+o(1)$ in probability under $\theta^\circ$.
Consequently, for fixed $u_0,\ldots,u_{M-1}$, the vector
$(\Xi_n(u_0),\ldots,\Xi_n(u_{M-1}))$ converges in distribution under
$\theta^\circ$ to $(\Xi(u_0),\ldots,\Xi(u_{M-1}))$, where
$\Xi(u)=\exp\{u\zeta-u^2J_1/2\}$ and $\zeta\sim\mathcal{N}(0,J_1)$. Note that
$\zeta/J_1\sim\mathcal{N}(0,\gamma_1^2)$ and
\[
\Xi(u)=\frac{\phi_{\gamma_1}(\zeta/J_1-u)}{\phi_{\gamma_1}(\zeta/J_1)}.
\]

\emph{Step 2: a finite prior.} Fix $c>0$ and $K>0$, points
$u_0,\ldots,u_{M-1}$ in $[-c,c]$, and positive weights
$\alpha_0,\ldots,\alpha_{M-1}$ that sum to $1$. For all large $n$ and every list,
\begin{align*}
n\cdot\sup_{|\theta-\theta^\circ|\le c/\sqrt{n}}\E_\theta\left\{\min_i
(\hat{\theta}_i(Y)-\theta)^2\right\}&\ge\sum_{j=0}^{M-1}\alpha_j\E_{n,u_j}
\left\{\mathcal{E}_K(T_n,u_j)\right\}\\
&\ge\E_{n,0}\left\{\sum_{j=0}^{M-1}\alpha_j\Xi_n(u_j)\mathcal{E}_K(T_n,u_j)
\right\}\\
&\ge\E_{n,0}\left\{\tilde{\Psi}(\Xi_n(u_0),\ldots,\Xi_n(u_{M-1}))\right\},
\end{align*}
where the second inequality is (\ref{eq:abscont}), and
\[
\tilde{\Psi}(z_0,\ldots,z_{M-1})=\inf_{v\in\reals^k}\sum_{j=0}^{M-1}\alpha_jz_j
\mathcal{E}_K(v,u_j),\qquad z_j\ge0.
\]
For a randomized list, $T_n$ depends also on a randomization that is
independent of $Y$ and whose distribution does not depend on $\theta$; the
first inequality holds as it stands, and the second and the third hold
conditionally on each value of the randomization, and hence also after
averaging over it. The right-hand side
does not depend on the list. The function $\tilde{\Psi}$ is non-negative, and
it is continuous, since it is an infimum of linear functions whose
coefficients lie in $[0,K]$, so that $|\tilde{\Psi}(z)-\tilde{\Psi}(z')|\le
K\sum_j\alpha_j|z_j-z_j'|$. By Step~1 and the portmanteau theorem,
\begin{align*}
\liminf_{n\to\infty}\E_{n,0}\left\{\tilde{\Psi}(\Xi_n(u_0),\ldots,
\Xi_n(u_{M-1}))\right\}&\ge\E\left\{\tilde{\Psi}(\Xi(u_0),\ldots,
\Xi(u_{M-1}))\right\}\\
&=\int_{\reals}\inf_{v\in\reals^k}\sum_{j=0}^{M-1}\alpha_j
\phi_{\gamma_1}(x-u_j)\mathcal{E}_K(v,u_j)\dd x,
\end{align*}
where the equality holds since $\tilde{\Psi}$ is positively homogeneous and
$\phi_{\gamma_1}>0$. (The integrand is $\tilde{\Psi}(\phi_{\gamma_1}(x-u_0),\ldots,
\phi_{\gamma_1}(x-u_{M-1}))$, which is continuous in $x$, since $\tilde{\Psi}$
is Lipschitz.) Thus, $\mathcal{R}_c$ is at
least the right-hand side, for every such choice of points and weights.

\emph{Step 3: the uniform prior.} Take $u_j=-c+2cj/(M-1)$ and $\alpha_j=1/M$,
$j=0,\ldots,M-1$. For fixed $x$ and $v$, the function
$g_v(u)=\phi_{\gamma_1}(x-u)\mathcal{E}_K(v,u)$ satisfies $0\le g_v\le
K\phi_{\gamma_1}(0)$, and it is Lipschitz with the constant
$K\sup_t|\phi_{\gamma_1}'(t)|+2\sqrt{K}\phi_{\gamma_1}(0)$, which depends
neither on $x$ nor on $v$, since $u\mapsto\min\{K,(v_i-u)^2\}$ is Lipschitz
with the constant $2\sqrt{K}$ for every $v_i$, a property preserved by the
minimum over $i$. Comparing the average of $g_v$ over the $M$ points with the
left Riemann sum with spacing $2c/(M-1)$, we obtain
\[
\left|\frac{1}{M}\sum_{j=0}^{M-1}g_v(u_j)-\frac{1}{2c}\int_{-c}^cg_v(u)
\dd u\right|\le\frac{2K\phi_{\gamma_1}(0)}{M}+\frac{c}{M-1}\left[K\sup_t
|\phi_{\gamma_1}'(t)|+2\sqrt{K}\phi_{\gamma_1}(0)\right].
\]
Hence, as $M\to\infty$,
\[
\frac{1}{M}\sum_{j=0}^{M-1}g_v(u_j)\to\mathcal{F}(x,v)=\frac{1}{2c}
\int_{-c}^cg_v(u)\dd u,
\]
uniformly in $x$ and $v$, and so the infima over $v$ converge as well. These
infima are bounded by $K\sup_{|u|\le c}\phi_{\gamma_1}(x-u)$, which is
integrable in $x$, and so, by dominated convergence and Step~2,
$\mathcal{R}_c\ge\int_{\reals}\inf_v\mathcal{F}(x,v)\dd x$.

\emph{Step 4: $c\to\infty$.} Let $Z\sim\mathcal{N}(0,1)$, and let
$\underline{D}_{k,K}=\inf_{v\in\reals^k}\E\{\mathcal{E}_K(v,\gamma_1Z)\}$. Fix
$r>0$. If $|x|\le c-r$, then $|u|>c$ implies $|u-x|>r$, and so, for every
$v$,
\begin{align*}
2c\mathcal{F}(x,v)&\ge\int_{\reals}\phi_{\gamma_1}(x-u)\mathcal{E}_K(v,u)\dd u
-2KQ(r/\gamma_1)\\
&=\E\{\mathcal{E}_K(v-x\mathbf{1},\gamma_1Z)\}-2KQ(r/\gamma_1)
\ge\underline{D}_{k,K}-2KQ(r/\gamma_1),
\end{align*}
where $\mathbf{1}=(1,\ldots,1)$. Since $\inf_v\mathcal{F}(x,v)\ge0$ for all
other $x$,
\[
\mathcal{R}_c\ge\frac{c-r}{c}\left[\underline{D}_{k,K}-2KQ(r/\gamma_1)\right]
\quad\text{for }c>r.
\]
Letting $c\to\infty$ and then $r\to\infty$,
$\mathcal{R}_k^\circ(\theta^\circ)\ge\underline{D}_{k,K}$ for every $K>0$.

\emph{Step 5: $K\to\infty$.} It remains to show that
$\lim_{K\to\infty}\underline{D}_{k,K}=\gamma_1^2D_k=D_k/J_1$. Clearly,
$\underline{D}_{k,K}$ is non-decreasing in $K$, and $\underline{D}_{k,K}\le
\gamma_1^2D_k$. Let $\bar{\reals}=[-\infty,+\infty]$, and extend
$\mathcal{E}_K$ to $\bar{\reals}^k\times\reals$ by $(\pm\infty-u)^2=+\infty$.
The extension is continuous in $v$, and so, by dominated convergence, so is
$v\mapsto\E\{\mathcal{E}_K(v,\gamma_1Z)\}$ on the compact set $\bar{\reals}^k$.
Its infimum over the dense subset $\reals^k$ is therefore its minimum over
$\bar{\reals}^k$, attained at some $v^K$. Take $K_l\to\infty$ such that
$v^{K_l}\to v^\star\in\bar{\reals}^k$. For fixed $K'$ and all $l$ with
$K_l\ge K'$, $\E\{\mathcal{E}_{K'}(v^{K_l},\gamma_1Z)\}\le\underline{D}_{k,K_l}$;
letting $l\to\infty$, $\E\{\mathcal{E}_{K'}(v^\star,\gamma_1Z)\}\le
\lim_K\underline{D}_{k,K}$, and letting $K'\to\infty$, by monotone convergence,
\[
\E\left\{\min_{i:\,|v_i^\star|<\infty}(v_i^\star-\gamma_1Z)^2\right\}\le
\lim_{K\to\infty}\underline{D}_{k,K}\le\gamma_1^2D_k,
\]
where a minimum over the empty set is $+\infty$. Hence, at least one, and at
most $k$, components of $v^\star$ are finite, and the left-hand side is at
least the minimum mean squared error of a quantizer of $\gamma_1Z$ with at
most $k$ points, which is $\gamma_1^2D_k$. Thus,
$\lim_K\underline{D}_{k,K}=\gamma_1^2D_k$, which completes the proof.


\begin{thebibliography}{99}

\bibitem{ZGSR26}
N.~Zlatanov, A.~Gohari, F.~Shahrivari, and M.~Rudakov, ``List estimation,''
\emph{IEEE Trans. Inform. Theory}, early access, 2026,
doi:10.1109/TIT.2026.3755786. Also available as arXiv:2603.25280.

\bibitem{Elias57}
P.~Elias, ``List decoding for noisy channels,'' Technical Report 335,
Research Laboratory of Electronics, MIT, Cambridge, MA, Sep. 1957.

\bibitem{Wozencraft58}
J.~M.~Wozencraft, ``List decoding,'' \emph{Quarterly Progress Report},
Research Laboratory of Electronics, MIT, vol.~48, pp.~90--95, Jan. 1958.

\bibitem{Forney68}
G.~D.~Forney, Jr., ``Exponential error bounds for erasure, list, and decision
feedback schemes,'' \emph{IEEE Trans. Inform. Theory}, vol.~14, no.~2,
pp.~206--220, Mar. 1968.

\bibitem{TV15}
I.~Tal and A.~Vardy, ``List decoding of polar codes,'' \emph{IEEE Trans.
Inform. Theory}, vol.~61, no.~5, pp.~2213--2226, May 2015.

\bibitem{RB74}
D.~C.~Rife and R.~R.~Boorstyn, ``Single-tone parameter estimation from
discrete-time observations,'' \emph{IEEE Trans. Inform. Theory}, vol.~20,
no.~5, pp.~591--598, Sep. 1974.

\bibitem{BV07}
H.~L.~Van Trees and K.~L.~Bell, Eds., \emph{Bayesian Bounds for Parameter
Estimation and Nonlinear Filtering/Tracking}. Piscataway, NJ: Wiley--IEEE
Press, 2007.

\bibitem{Cramer46}
H.~Cram\'er, \emph{Mathematical Methods of Statistics}. Princeton, NJ:
Princeton University Press, 1946.

\bibitem{Rao45}
C.~R.~Rao, ``Information and the accuracy attainable in the estimation of
statistical parameters,'' \emph{Bull. Calcutta Math. Soc.}, vol.~37,
pp.~81--91, 1945.

\bibitem{Barankin49}
E.~W.~Barankin, ``Locally best unbiased estimates,'' \emph{Ann. Math.
Statist.}, vol.~20, no.~4, pp.~477--501, Dec. 1949.

\bibitem{VanTrees68}
H.~L.~Van Trees, \emph{Detection, Estimation, and Modulation Theory, Part I}.
New York: Wiley, 1968.

\bibitem{BZ76}
B.~Z.~Bobrovsky and M.~Zakai, ``A lower bound on the estimation error for
certain diffusion processes,'' \emph{IEEE Trans. Inform. Theory}, vol.~22,
no.~1, pp.~45--52, Jan. 1976.

\bibitem{WW85}
A.~J.~Weiss and E.~Weinstein, ``A lower bound on the mean-square error in
random parameter estimation,'' \emph{IEEE Trans. Inform. Theory}, vol.~31,
no.~5, pp.~680--682, Sep. 1985.

\bibitem{ZZ69}
J.~Ziv and M.~Zakai, ``Some lower bounds on signal parameter estimation,''
\emph{IEEE Trans. Inform. Theory}, vol.~15, no.~3, pp.~386--391, May 1969.

\bibitem{CZZ75}
D.~Chazan, M.~Zakai, and J.~Ziv, ``Improved lower bounds on signal parameter
estimation,'' \emph{IEEE Trans. Inform. Theory}, vol.~21, no.~1, pp.~90--93,
Jan. 1975.

\bibitem{BT74}
S.~Bellini and G.~Tartara, ``Bounds on error in signal parameter
estimation,'' \emph{IEEE Trans. Commun.}, vol.~22, no.~3, pp.~340--342,
Mar. 1974.

\bibitem{BSEV97}
K.~L.~Bell, Y.~Steinberg, Y.~Ephraim, and H.~L.~Van Trees, ``Extended
Ziv--Zakai lower bound for vector parameter estimation,'' \emph{IEEE Trans.
Inform. Theory}, vol.~43, no.~2, pp.~624--637, Mar. 1997.

\bibitem{Shannon59}
C.~E.~Shannon, ``Coding theorems for a discrete source with a fidelity
criterion,'' \emph{IRE Nat. Conv. Rec.}, pt.~4, pp.~142--163, 1959.

\bibitem{Berger71}
T.~Berger, \emph{Rate Distortion Theory: A Mathematical Basis for Data
Compression}. Englewood Cliffs, NJ: Prentice-Hall, 1971.

\bibitem{CT06}
T.~M.~Cover and J.~A.~Thomas, \emph{Elements of Information Theory}, 2nd ed.
Hoboken, NJ: Wiley, 2006.

\bibitem{Bell95}
K.~L.~Bell, ``Performance bounds in parameter estimation with application to
bearing estimation,'' Ph.D. dissertation, George Mason University, Fairfax,
VA, 1995.

\bibitem{JDC24}
M.~Jeong, A.~Dytso, and M.~Cardone, ``A comprehensive study on Ziv--Zakai
lower bounds on the MMSE,'' \emph{IEEE Trans. Inform. Theory}, vol.~71,
no.~4, pp.~3214--3236, Apr. 2025.

\bibitem{Merhav12}
N.~Merhav, ``On optimum parameter modulation-estimation from a large
deviations perspective,'' \emph{IEEE Trans. Inform. Theory}, vol.~58, no.~12,
pp.~7215--7225, Dec. 2012.

\bibitem{Merhav24}
N.~Merhav, ``Two new families of local asymptotically minimax lower bounds in
parameter estimation,'' \emph{Entropy}, vol.~26, no.~11, paper 944, Nov. 2024.

\bibitem{BBV08}
M.-F.~Balcan, A.~Blum, and S.~Vempala, ``A discriminative framework for
clustering via similarity functions,'' in \emph{Proc. 40th Annual ACM
Symposium on Theory of Computing (STOC)}, pp.~671--680, 2008.

\bibitem{CSV17}
M.~Charikar, J.~Steinhardt, and G.~Valiant, ``Learning from untrusted data,''
in \emph{Proc. 49th Annual ACM Symposium on Theory of Computing (STOC)},
pp.~47--60, 2017.

\bibitem{DKS18}
I.~Diakonikolas, D.~M.~Kane, and A.~Stewart, ``List-decodable robust mean
estimation and learning mixtures of spherical Gaussians,'' in \emph{Proc. 50th
Annual ACM Symposium on Theory of Computing (STOC)}, pp.~1047--1060, 2018.

\bibitem{CCKL25}
Z.~Chen, S.~Compton, D.~M.~Kane, and J.~Li, ``High-accuracy list-decodable
mean estimation,'' arXiv:2511.17822, Nov. 2025.

\bibitem{GBK12}
A.~Guzman-Rivera, D.~Batra, and P.~Kohli, ``Multiple choice learning:
learning to produce multiple structured outputs,'' in \emph{Advances in
Neural Information Processing Systems 25 (NIPS 2012)}, 2012.

\bibitem{LPCRCB16}
S.~Lee, S.~Purushwalkam, M.~Cogswell, V.~Ranjan, D.~Crandall, and D.~Batra,
``Stochastic multiple choice learning for training diverse deep ensembles,''
in \emph{Advances in Neural Information Processing Systems 29 (NIPS 2016)},
pp.~2119--2127, 2016.

\bibitem{RLDBTNH17}
C.~Rupprecht, I.~Laina, R.~DiPietro, M.~Baust, F.~Tombari, N.~Navab, and
G.~D.~Hager, ``Learning in an uncertain world: representing ambiguity through
multiple hypotheses,'' in \emph{Proc. IEEE International Conference on
Computer Vision (ICCV)}, pp.~3591--3600, 2017.

\bibitem{LPRFEXP24}
V.~Letzelter, D.~Perera, C.~Rommel, M.~Fontaine, S.~Essid, G.~Richard, and
P.~P\'erez, ``Winner-takes-all learners are geometry-aware conditional density
estimators,'' in \emph{Proc. 41st International Conference on Machine
Learning (ICML)}, PMLR vol.~235, pp.~27254--27287, 2024.

\bibitem{AM98a}
E.~Arikan and N.~Merhav, ``Guessing subject to distortion,'' \emph{IEEE Trans.
Inform. Theory}, vol.~44, no.~3, pp.~1041--1056, May 1998.

\bibitem{AM98b}
E.~Arikan and N.~Merhav, ``Joint source-channel coding and guessing with
application to sequential decoding,'' \emph{IEEE Trans. Inform. Theory},
vol.~44, no.~5, pp.~1756--1769, Sep. 1998.

\bibitem{CM22}
A.~Cohen and N.~Merhav, ``Universal randomized guessing subject to
distortion,'' \emph{IEEE Trans. Inform. Theory}, vol.~68, no.~12,
pp.~7714--7734, Dec. 2022.

\bibitem{SC16}
C.~Schieler and P.~Cuff, ``The henchman problem: Measuring secrecy by the
minimum distortion in a list,'' \emph{IEEE Trans. Inform. Theory}, vol.~62,
no.~6, pp.~3436--3450, Jun. 2016.

\bibitem{GL00}
S.~Graf and H.~Luschgy, \emph{Foundations of Quantization for Probability
Distributions}, Lecture Notes in Mathematics, vol.~1730. Berlin: Springer,
2000.

\bibitem{Max60}
J.~Max, ``Quantizing for minimum distortion,'' \emph{IRE Trans. Inform.
Theory}, vol.~6, no.~1, pp.~7--12, Mar. 1960.

\bibitem{Lloyd82}
S.~P.~Lloyd, ``Least squares quantization in PCM,'' \emph{IEEE Trans. Inform.
Theory}, vol.~28, no.~2, pp.~129--137, Mar. 1982.

\bibitem{PD51}
P.~F.~Panter and W.~Dite, ``Quantization distortion in pulse-count modulation
with nonuniform spacing of levels,'' \emph{Proc. IRE}, vol.~39, no.~1,
pp.~44--48, Jan. 1951.

\bibitem{LL01}
E.~H.~Lieb and M.~Loss, \emph{Analysis}, 2nd ed., Graduate Studies in
Mathematics, vol.~14. Providence, RI: American Mathematical Society, 2001.

\bibitem{Stam59}
A.~J.~Stam, ``Some inequalities satisfied by the quantities of information of
Fisher and Shannon,'' \emph{Information and Control}, vol.~2, no.~2,
pp.~101--112, Jun. 1959.

\bibitem{Carlen91}
E.~A.~Carlen, ``Superadditivity of Fisher's information and logarithmic
Sobolev inequalities,'' \emph{J. Funct. Anal.}, vol.~101, no.~1, pp.~194--211,
1991.

\bibitem{DCT91}
A.~Dembo, T.~M.~Cover, and J.~A.~Thomas, ``Information theoretic
inequalities,'' \emph{IEEE Trans. Inform. Theory}, vol.~37, no.~6,
pp.~1501--1518, Nov. 1991.

\bibitem{XR17}
A.~Xu and M.~Raginsky, ``Information-theoretic lower bounds on Bayes risk in
decentralized estimation,'' \emph{IEEE Trans. Inform. Theory}, vol.~63,
no.~3, pp.~1580--1600, Mar. 2017.

\bibitem{GL95}
R.~D.~Gill and B.~Y.~Levit, ``Applications of the van Trees inequality: a
Bayesian Cram\'er--Rao bound,'' \emph{Bernoulli}, vol.~1, no.~1--2,
pp.~59--79, 1995.

\bibitem{CS99}
J.~H.~Conway and N.~J.~A.~Sloane, \emph{Sphere Packings, Lattices and Groups},
3rd ed. New York: Springer, 1999.

\bibitem{Tsy09}
A.~B.~Tsybakov, \emph{Introduction to Nonparametric Estimation}. New York:
Springer, 2009.

\bibitem{SC21}
J.~Scarlett and V.~Cevher, ``An introductory guide to Fano's inequality with
applications in statistical estimation,'' in \emph{Information-Theoretic
Methods in Data Science}, M.~R.~D.~Rodrigues and Y.~C.~Eldar, Eds.
Cambridge: Cambridge University Press, 2021, ch.~16.

\bibitem{DW13}
J.~C.~Duchi and M.~J.~Wainwright, ``Distance-based and continuum Fano
inequalities with applications to statistical estimation,''
arXiv:1311.2669, Dec. 2013.

\bibitem{RS14}
M.~Raginsky and I.~Sason, ``Concentration of measure inequalities in
information theory, communications, and coding,'' 2nd ed.,
arXiv:1212.4663, 2014. First edition: \emph{Found. Trends Commun. Inf.
Theory}, vol.~10, no.~1--2, pp.~1--246, 2013.

\bibitem{Sason19}
I.~Sason, ``On data-processing and majorization inequalities for
$f$-divergences with applications,'' \emph{Entropy}, vol.~21, no.~10, paper
1022, Oct. 2019.

\bibitem{Dulek23}
B.~D\"{u}lek, ``Novel Fano type lower bounds on the minimum error probability
of list $M$-ary hypothesis testing,'' \emph{Turkish J. Math.}, vol.~47,
no.~2, pp.~678--686, 2023.

\bibitem{LeCam86}
L.~Le~Cam, \emph{Asymptotic Methods in Statistical Decision Theory}. New
York: Springer, 1986.

\bibitem{vdV98}
A.~W.~van der Vaart, \emph{Asymptotic Statistics}. Cambridge: Cambridge
University Press, 1998.

\bibitem{WW88}
E.~Weinstein and A.~J.~Weiss, ``A general class of lower bounds in parameter
estimation,'' \emph{IEEE Trans. Inform. Theory}, vol.~34, no.~2,
pp.~338--342, Mar. 1988.

\bibitem{Zador82}
P.~L.~Zador, ``Asymptotic quantization error of continuous signals and the
quantization dimension,'' \emph{IEEE Trans. Inform. Theory}, vol.~28, no.~2,
pp.~139--149, Mar. 1982.

\bibitem{Blachman65}
N.~M.~Blachman, ``The convolution inequality for entropy powers,''
\emph{IEEE Trans. Inform. Theory}, vol.~11, no.~2, pp.~267--271, Apr. 1965.

\bibitem{Barron86}
A.~R.~Barron, ``Entropy and the central limit theorem,'' \emph{Ann.
Probab.}, vol.~14, no.~1, pp.~336--342, Jan. 1986.

\bibitem{EGK26}
N.~El~Fartass, L.~Gavalakis, and I.~Kontoyiannis, ``$L^1$ stability of the
entropy power inequality in $\reals^d$ without moment assumptions,''
arXiv:2611.27790, Nov. 2026.

\bibitem{Zamir98}
R.~Zamir, ``A proof of the Fisher information inequality via a data
processing argument,'' \emph{IEEE Trans. Inform. Theory}, vol.~44, no.~3,
pp.~1246--1250, May 1998.

\end{thebibliography}
\end{document}